\documentclass[%
 onecolumn,
superscriptaddress,
 notitlepage,
 amsmath,amssymb,
 aps, physrev,
floatfix,
]{revtex4-2}
\usepackage{placeins}  

\usepackage{graphicx}
\usepackage{dcolumn}
\usepackage{bm}

\usepackage{hyperref}
\hypersetup{
    colorlinks=true,
    linkcolor=blue,
    citecolor=red,
    urlcolor=blue,
    linktoc=all
}

\begin{document}


\title{Energy Extraction and Hotspot Imaging Driven by Magnetic Reconnection in Rotating Hairy Horndeski Black Holes}

\author{Shi-Hao Wang}
\email{shwangphys@163.com}
\affiliation{School of Physics and Astronomy, China West Normal University, Nanchong 637000, China}

\author{Ke-Jian He}
\email{kjhe94@163.com}
\affiliation{Department of Mechanics, Chongqing Jiaotong University, Chongqing 400000, China}

\author{Guo-Ping Li}
\email{gpliphys@yeah.net}
\thanks{Corresponding author}
\affiliation{School of Physics and Astronomy, China West Normal University, Nanchong 637000, China}

\author{Yuan Meng}
\email{mengyuanphy@163.com}
\thanks{Corresponding author}
\affiliation{School of Physics and Astronomy, China West Normal University, Nanchong 637000, China}


\begin{abstract}
In this paper, we investigate magnetic reconnection driven energy extraction from rotating hairy Horndeski black holes and its potential observational signatures. First, we study energy extraction through magnetic reconnection for plasma moving along prograde circular and plunging trajectories in the equatorial plane, examining the effects of the black hole spin, hair parameter, plasma magnetization, and magnetic field orientation angle on the energy extraction conditions, allowed extraction regions, extraction power, and efficiency. We further model the plasma components produced by magnetic reconnection as Gaussian hotspots and calculate their trajectories, intensity distributions on the observer's image, and corresponding light curves. The results show that, as the negative hair parameter $h$ decreases, the allowed parameter region for energy extraction through magnetic reconnection becomes progressively narrower. Meanwhile, the extraction efficiency increases as the hair parameter $h$ decreases. Compared with circular orbits, plunging trajectories generally allow energy extraction over a wider parameter region and at lower black hole spins, with higher extraction power and efficiency overall. The hotspot imaging results show that, when the energy extraction conditions are satisfied, multiple flare peaks arise from different emitting components and their images of different orders. In particular, the flare associated with the secondary image of the negative energy decelerated component may provide a potential observational signature of black hole rotational energy extraction driven by magnetic reconnection. By comparison, when the energy extraction conditions are not satisfied, magnetic reconnection still produces accelerated and decelerated components, but both have positive energies at infinity, and the radiation contribution from the decelerated component is relatively weak. Consequently, the two cases exhibit different observational features in their light curves, which may provide potential observational clues for determining whether energy extraction occurs during magnetic reconnection. In addition, variations in the scalar hair parameter affect both the hotspot images and the corresponding light curves. In particular, as $|h|$ increases, the flare associated with the secondary image of the decelerated component becomes significantly weaker, despite the increasing absolute value of the negative energy carried by this component. This indicates that the magnitude of the negative energy carried by the decelerated component alone does not directly determine the observed intensity of its secondary image.

\end{abstract}

\maketitle

\setcounter{tocdepth}{2} 
\tableofcontents

\section{Introduction}

Black holes are compact objects predicted by general relativity and characterized by the presence of an event horizon. In recent years, advances in gravitational-wave astronomy and very long baseline interferometry have provided compelling observational evidence for their existence. The detection of gravitational waves from binary black hole mergers by the Laser Interferometer Gravitational Wave Observatory (LIGO) provided direct observational evidence for the existence of binary black hole systems \cite{LIGOScientific:2016aoc,LIGOScientific:2016sjg}. Subsequently, the Event Horizon Telescope (EHT) Collaboration obtained horizon-scale images revealing the characteristic emission structures and shadows of the supermassive black holes M87* and Sgr A* \cite{EventHorizonTelescope:2019dse,EventHorizonTelescope:2022wkp}. These remarkable observational achievements have not only deepened our understanding of black hole properties but also opened new avenues for probing spacetime geometry in strong gravitational fields and testing general relativity.

Beyond their importance in testing theories of gravity, black holes also play a central role in a variety of high energy astrophysical phenomena, including active galactic nuclei (AGNs) \cite{McClintock:2011zq}, gamma-ray bursts (GRBs) \cite{Lee:1999se,Tchekhovskoy:2008gq}, and ultraluminous X-ray sources (ULXs) \cite{King:2001pm}, some of which may be powered by accreting black holes. These phenomena are often accompanied by enormous energy release, which can originate primarily from two sources: the gravitational binding energy liberated through accretion onto a black hole and the energy extracted from the black hole itself, particularly its rotational energy. The latter provides a potentially powerful energy reservoir that can be tapped through various mechanisms, such as the Penrose process and the Blandford–Znajek mechanism. Therefore, investigating the mechanisms responsible for extracting energy from black holes is essential for understanding the physical processes underlying relativistic jet formation and other high energy astrophysical phenomena.

Christodoulou first demonstrated that a Kerr black hole with mass $M$ and spin parameter $a$ possesses an irreducible mass component \cite{Christodoulou:1970wf}
\begin{equation}
M_{\mathrm{irr}} =
M\sqrt{\frac{1}{2}\left(1+\sqrt{1-\frac{a^2}{M^2}}\right)}.
\end{equation}
Here, $a=J/M$ is the Kerr rotation parameter, where $J$ denotes the angular momentum of the black hole. The irreducible mass is directly related to the area of the event horizon through $A_H=4\pi(r_H^2+a^2)=16\pi M_{\mathrm{irr}}^2$,
where $r_H=M+\sqrt{M^2-a^2}$ is the radius of the event horizon. Furthermore, according to the Bekenstein-Hawking formula, the black hole entropy is proportional to the horizon area
$S_{\mathrm{BH}} = (k_B c^3/4G\hbar)A_H$, where $k_B$, $G$, $\hbar$, and $c$ denote the Boltzmann constant, the gravitational constant, the reduced Planck constant, and the speed of light in vacuum, respectively \cite{Bekenstein:1972tm,Bekenstein:1973ur,Hawking:1974rv,Hawking:1975vcx}. According to the classical area theorem, the horizon area cannot decrease in any classical physical process satisfying the appropriate energy conditions. Consequently, the irreducible mass cannot decrease, and the maximum extractable energy from a Kerr black hole is given by its rotational energy
\begin{equation}
E_{\mathrm{rot}}
=M-M_{\mathrm{irr}}
=
\left[
1-\sqrt{\frac{1}{2}
\left(1+\sqrt{1-\frac{a^2}{M^2}}\right)}
\right]M.
\end{equation}
In particular, for an extremal Kerr black hole ($a=M$), the maximum extractable rotational energy amounts to approximately $29\%$ of the black hole's total mass, corresponding to $E_{\mathrm{rot}}\simeq 0.29M$ \cite{Christodoulou:1971pcn}.

The idea of extracting energy from rotating black holes can be traced back to the classical Penrose process proposed by Penrose\cite{Penrose:1969pc}. This process exploits the existence of orbits with negative Killing energy within the ergosphere, providing a mechanism for extracting the rotational energy of a black hole. Specifically, an incident particle entering the ergosphere splits into two fragments, which subsequently follow different trajectories. One fragment falls into the black hole, while the other can escape to infinity. If the infalling fragment satisfies the appropriate dynamical conditions and possesses negative Killing energy, energy conservation dictates that the escaping fragment can carry more energy than the initial incident particle, thereby extracting rotational energy from the black hole.

Although the Penrose process provides a theoretical mechanism for extracting rotational energy from black holes, its realization in astrophysical environments remains subject to several limitations. On the one hand, particle splitting must satisfy stringent kinematic constraints, particularly requiring a sufficiently large relative velocity between the resulting fragments \cite{Bardeen:1972fi}. This makes the process difficult to realize naturally in realistic astrophysical environments. On the other hand, the conventional Penrose process lacks a viable physical trigger and has relatively limited energy extraction efficiency, making it difficult to account for observed high-energy astrophysical phenomena by itself \cite{Wald1974EnergyLimits}. To address these limitations, various mechanisms for extracting energy from black holes have been proposed, including the magnetic Penrose process \cite{Wagh1985Revival}, the Blandford–Znajek (BZ) process \cite{Blandford:1977ds}, the collisional Penrose process \cite{Piran1975Collisions}, the magnetohydrodynamic (MHD) Penrose process \cite{Takahashi1990MHD}, and superradiant scattering \cite{Teukolsky:1974yv}.

Building on these developments, Comisso and Asenjo introduced magnetic reconnection into the study of energy extraction from Kerr black holes, establishing a theoretical framework for extracting rotational energy through this mechanism \cite{Comisso:2020ykg}. They analyzed the corresponding energy extraction power and efficiency. Subsequently, this mechanism was further extended to other spacetimes \cite{Zhou:2026nlc,Suleiman:2026iul,Jaguri:2026yxx,Yao:2026cvs,Zeng:2025olq,Long:2024tws,Li:2023nmy,Carleo:2022qlv,Rodriguez:2024jzw,Zeng:2025vjt,Zhang:2024rvk,Wang:2022qmg,Vishvakarma:2026aeb,Aslam:2026uxx,Sultan:2026nrj,Khodadi:2023juk,Wang:2025pqh,Li:2023htz,Cheng:2025qlc,Wei:2022jbi,Ye:2023xyv,Wen-Qi:2026olw,Wang:2026aaq,Liu:2026ifu,Zhang:2024ptp,Liu:2022qnr}. Furthermore, Camilloni et al.\cite{Camilloni2025Penrose} investigated how plasmoids generated during magnetic reconnection can drive the Penrose process. Their results indicate that, under appropriate conditions, a parent plasmoid can split into two components with different energies. One component escapes to infinity, while the other carries negative Killing energy and falls into the black hole, thereby extracting its rotational energy. This mechanism provides a further theoretical basis for understanding the connection between magnetic reconnection and energy extraction from black holes.

Meanwhile, observations of near-infrared flares from Sgr A* by the GRAVITY Collaboration have revealed that the observed centroid motion is consistent with an orbiting hotspot model at a radius of approximately nine gravitational radii \cite{GRAVITY2020Flares}. This observational result provides a new avenue for investigating the dynamics and spacetime structure in the strong gravity region surrounding black holes through hotspot models. With continued advances in observational techniques, future high resolution observations may help probe emission structures closer to black holes and potentially provide information about radiative processes occurring within the ergosphere. In this context, alongside investigating the magnetic reconnection driven Penrose process and its associated energy extraction mechanism, it is also important to explore the potential observational signatures of this process. Previous studies have conducted investigations of the imaging characteristics of hotspots associated with magnetic reconnection
\cite{Wang:2026trt,Zeng:2025mxs,Wang:2025dyw,Zhao:2025ouq}, providing a basis for further exploration of the observational signatures of the magnetic reconnection driven Penrose process. 

On the other hand, general relativity describes gravitational interactions through the spacetime metric, whereas scalar-tensor theories of gravity introduce an additional scalar field, providing a broader theoretical framework for investigating gravitational phenomena beyond general relativity. Among these theories, Horndeski theory is the most general scalar-tensor theory in four dimensional spacetime that yields second order equations of motion. It introduces an additional scalar field $\phi$, which influences gravitational dynamics through its kinetic term, derivative interactions, and couplings to spacetime curvature \cite{Kobayashi2019Horndeski}. A defining feature of Horndeski theory is that the equations of motion for both the metric and the scalar field contain derivatives of at most second order. In general, non-degenerate higher-derivative theories can give rise to additional Ostrogradsky ghost degrees of freedom, which are associated with an unbounded Hamiltonian and potential instabilities. In Horndeski theory, however, the terms in the action are constructed in specific combinations such that the higher-order derivatives arising from the variation cancel each other, thereby ensuring that the resulting field equations remain second order
\cite{Kobayashi2019Horndeski,Horndeski:1974wa}. Horndeski theory provides an important framework for exploring gravitational phenomena beyond general relativity, with applications ranging from cosmic acceleration to strong-field gravity and the physics of compact objects. In particular, in strong-gravity regimes, the additional scalar degree of freedom and its coupling to spacetime geometry can modify the gravitational field structure, potentially leading to deviations from the predictions of general relativity in relevant physical processes. Nevertheless, the presence of second-order field equations does not guarantee that all solutions of the theory are physically stable. Therefore, it is necessary to examine the propagation of perturbations, potential ghost and gradient instabilities in specific backgrounds, as well as constraints imposed by cosmological and gravitational wave observations\cite{Kobayashi2019Horndeski}.

In general relativity, the exterior spacetime of an isolated black hole is typically characterized by a small number of parameters, such as its mass, angular momentum, and electric charge. If a nontrivial scalar-field configuration exists outside the black hole, this additional field structure is generally referred to as scalar hair. It should be noted that scalar hair does not necessarily correspond to an independent conserved quantity analogous to electric charge; its associated parameters may either be independent of the standard black hole parameters or be determined by the black hole parameters and the coupling constants of the underlying theory \cite{Babichev:2016rlq}. For shift-symmetric Horndeski theories satisfying certain conditions, the no-hair theorem states that static, spherically symmetric, and asymptotically flat black holes cannot support nontrivial scalar hair, implying that the scalar field must be constant. This conclusion relies on the assumptions concerning the scalar-field dynamics and the regularity of the shift-symmetric Noether current at the black hole horizon \cite{Hui:2012qt,Bergliaffa:2021diw}. However, by appropriately choosing the quartic coupling function in Horndeski theory, the dependence of the radial component of the Noether current on the radial derivative of the scalar field $\phi'$ is modified. Consequently, the condition $J^r=0$ does not necessarily require $\phi'=0$, but can also admit a nontrivial branch with $\phi'\neq 0$, thereby allowing nontrivial scalar-field configurations. Substituting such a configuration into the gravitational field equations yields a static, spherically symmetric hairy black hole solution whose metric function $f(r)$ contains an additional logarithmic correction associated with the scalar hair\cite{Bergliaffa:2021diw}. Furthermore, a rotating counterpart of the static solution was constructed using the Newman-Janis algorithm, yielding a rotating hairy black hole metric in the Horndeski framework \cite{Walia2022RotatingHorndeski,Newman1965Janis}.

Since then, hairy black holes in Horndeski gravity have attracted considerable attention, particularly in the contexts of particle dynamics and energy extraction. Studies of particle dynamics have mainly focused on the orbital precession of test particles and the spin precession of gyroscopes in rotating Horndeski spacetimes characterized by a scalar hair parameter $h$ \cite{OrbitalPrecessionHorndeski}. Other investigations have examined the stability of equatorial circular orbits, radial and vertical epicyclic frequencies, periastron precession, and Lense-Thirring precession \cite{Ashraf2025OrbitalQPOs}. Regarding energy extraction and wave phenomena, investigations have addressed scalar superradiant scattering, energy extraction, and superradiant instabilities of rotating hairy Horndeski black holes \cite{Jha2023Superradiance}, as well as the magnetic Penrose process in the presence of a uniform magnetic field
\cite{Wang2026MagneticPenrose}. On the other hand, the optical properties and imaging characteristics of these black holes have also received considerable attention. Related studies have explored photon dynamics, black hole shadows, quasinormal modes, and the optical properties of geometrically thin accretion disks around spherically symmetric Horndeski black holes \cite{Luo2025HorndeskiOptical,Kuang:2024ugn,Meng:2023htc}. Observational images of spherically symmetric hairy black holes illuminated by tilted thin accretion disks \cite{Hu2024TiltedDisk}, as well as the properties and imaging characteristics of thin accretion disks around rotating hairy Horndeski black holes \cite{HeydariFard2024ThinDisk}, have also been investigated. Furthermore, shadow images, redshift distributions, and gravitational lensing bands of Kerr-like rotating hairy Horndeski black holes have been systematically analyzed under both point source illumination model and thin accretion disk illumination models \cite{Zeng2026ProbingHorndeski}. More recent studies have extended this line of research to black hole polarization imaging and photon propagation in plasma environments. In particular, the effects of the scalar hair parameter on the electric vector position angle (EVPA) in near-horizon images of rotating hairy Horndeski black holes have been investigated \cite{Chen2025NearHorizonPolarization}. Meanwhile, photon propagation in plasma media has been analyzed using the Hamilton-Jacobi method, with comparisons between homogeneous and inhomogeneous plasma distributions and their effects on black hole shadows \cite{HeydariFard2025Plasma}.

In this paper, we investigate magnetic reconnection and the associated hotspot images around rotating hairy Horndeski black holes, focusing on the effects of scalar hair on energy extraction and its observational signatures. The remainder of this paper is organized as follows. Section \ref{HairyHorndeski} describes the spacetime geometry of rotating hairy Horndeski black holes. Section \ref{Circular} investigates magnetic reconnection along circular orbits, while Section \ref{Plunging} examines reconnection along plunging trajectories. Section \ref{Hotspot} introduces the hotspot model and the imaging method. Section \ref{Imaging} presents the hotspot imaging results for cases with and without energy extraction. Section \ref{seceffect} examines the effects of the scalar hair parameter on hotspot images and light curves. Finally, Section \ref{secconclusion} summarizes our main results and conclusions. Throughout this paper, we adopt natural units ($G=c=1$) and set the black hole mass to $M=1$.

\section{Rotating Hairy Horndeski Black Hole Spacetime}
\label{HairyHorndeski}
We consider the shift-symmetric sector of Horndeski theory, whose action takes the following form \cite{Kobayashi2011Generalized,Horndeski:1974wa}
\begin{equation}
\begin{aligned}
S = \int d^4x\,\sqrt{-g}\,\Biggl\{
& Q_2(\chi)+Q_3(\chi)\Box\phi+Q_4(\chi)R
\\
& +Q_{4,\chi}\Bigl[
    (\Box\phi)^2
    -(\nabla^\mu\nabla^\nu\phi)
     (\nabla_\mu\nabla_\nu\phi)
  \Bigr]
\\
& +Q_5(\chi)G_{\mu\nu}\nabla^\mu\nabla^\nu\phi
\\
& -\frac{1}{6}Q_{5,\chi}\Bigl[
    (\Box\phi)^3
    -3(\Box\phi)
      (\nabla^\mu\nabla^\nu\phi)
      (\nabla_\mu\nabla_\nu\phi)
\\
& \qquad\qquad
    +2(\nabla_\mu\nabla_\nu\phi)
      (\nabla^\nu\nabla^\rho\phi)
      (\nabla_\rho\nabla^\mu\phi)
  \Bigr]
\Biggr\}.
\end{aligned}
\end{equation}
Following Ref. \cite{Bergliaffa:2021diw}, we restrict our consideration to the sector with $Q_5=0$, thereby simplifying the action to
\begin{equation}
\begin{aligned}
S = \int d^4x\,\sqrt{-g}\,\Bigl\{
& Q_2(\chi)+Q_3(\chi)\Box\phi+Q_4(\chi)R
\\
& +Q_{4,\chi}\Bigl[
(\Box\phi)^2
-(\nabla^\mu\nabla^\nu\phi)
 (\nabla_\mu\nabla_\nu\phi)
\Bigr]
\Bigr\}.
\end{aligned}
\end{equation}
Here, $g\equiv\det(g_{\mu\nu})$ is the determinant of the metric tensor, $R$ denotes the Ricci scalar, and $\chi=-\partial^\mu\phi\partial_\mu\phi/2$ represents the scalar-field kinetic term. The functions $Q_i$ ($i=2,3,4$) are arbitrary functions of $\chi$, and $Q_{i,\chi}\equiv\partial Q_i/\partial\chi$. To obtain a static hairy black hole solution, we choose specific forms of the coupling functions in the above Horndeski theory and adopt a static, spherically symmetric ansatz for the metric and scalar field. The model parameters are determined by requiring the radial Noether current to vanish asymptotically and the scalar-field energy to remain finite. With these conditions, the scalar-field equation admits a nontrivial branch satisfying $J^r=0$, which gives rise to a nonvanishing radial derivative of the scalar field. Substituting this solution into the gravitational field equations, we obtain a static, spherically symmetric hairy black hole metric with a logarithmic correction to the metric function. The resulting spacetime metric takes the following form in standard static coordinates\cite{Bergliaffa:2021diw}
\begin{equation}
ds^2=-f(r)dt^2+\frac{dr^2}{f(r)}
+r^2\left(d\theta^2+\sin^2\theta d\varphi^2\right).
\end{equation}
Here, the metric function is given by
\begin{equation}
f(r)=1-\frac{2M}{r}+\frac{h}{r}\ln\left(\frac{r}{2M}\right),
\end{equation}
where $M$ denotes the black hole mass and $h$ is the scalar hair parameter. The horizons of the static black hole are determined by the condition $f(r)=0$. For $h/M>0$, the spacetime possesses a single horizon located at $r=2M$. In contrast, for $-2<h/M<0$, there are two horizons: an outer event horizon at $r_+=2M$ and an inner Cauchy horizon at $r_-$, whose location is determined numerically from $f(r_-)=0$. In this work, we restrict our analysis to the latter parameter range \cite{Kumar:2021cyl,Atamurotov:2022slw,Afrin:2021wlj}. The rotating counterpart can be constructed from the static solution using the Newman--Janis algorithm\cite{Newman1965Janis}. The resulting metric in Boyer-Lindquist coordinates takes the following form \cite{Walia2022RotatingHorndeski}
\begin{equation}
\begin{aligned}
ds^2 ={}&
-\frac{\Delta-a^2\sin^2\theta}{\Sigma}\,dt^2
+\frac{\Sigma}{\Delta}\,dr^2
+\Sigma\,d\theta^2
\\
&-\frac{2a(r^2+a^2-\Delta)\sin^2\theta}{\Sigma}
\,dt\,d\varphi
\\
&+\frac{\bigl[(r^2+a^2)^2
-a^2\Delta\sin^2\theta\bigr]\sin^2\theta}{\Sigma}
\,d\varphi^2,
\end{aligned}
\end{equation}
where
\begin{equation}
\Sigma=r^2+a^2\cos^2\theta,
\qquad
\Delta=r^2-2Mr+a^2+hr\ln\left(\frac{r}{2M}\right),
\end{equation}
here, $a$ is the spin parameter. The metric reduces to the Kerr metric when $h=0$. The event horizon is located at the largest positive root of $\Delta(r)=0$, which is determined by
\begin{equation}
r^2-2Mr+a^2+hr\ln\left(\frac{r}{2M}\right)=0.
\end{equation}
Since an analytical solution is generally unavailable, the event horizon must be determined numerically. On the other hand, the static limit surface is defined by the condition $g_{tt}=0$ and forms the outer boundary of the ergosphere. From the rotating black hole metric, the static limit surface is determined by
\begin{equation}
r^2-2Mr+a^2\cos^2\theta
+hr\ln\left(\frac{r}{2M}\right)=0.
\end{equation}
This equation also generally requires a numerical solution. In particular, on the equatorial plane, $\theta=\pi/2$, it simplifies to
\begin{equation}
r^2-2Mr+hr\ln\left(\frac{r}{2M}\right)=0.
\end{equation}
It is evident that the static limit equation on the equatorial plane is independent of the spin parameter $a$ and always admits $r=2M$ as a root. This root is also independent of the scalar hair parameter $h$. Therefore, for parameter values corresponding to black holes with an event horizon, the outer boundary of the ergosphere on the equatorial plane remains fixed at $r=2M$.

\begin{figure}[htbp]
    \centering
    \begin{minipage}{0.45\textwidth}
        \centering
    \includegraphics[width=\linewidth]{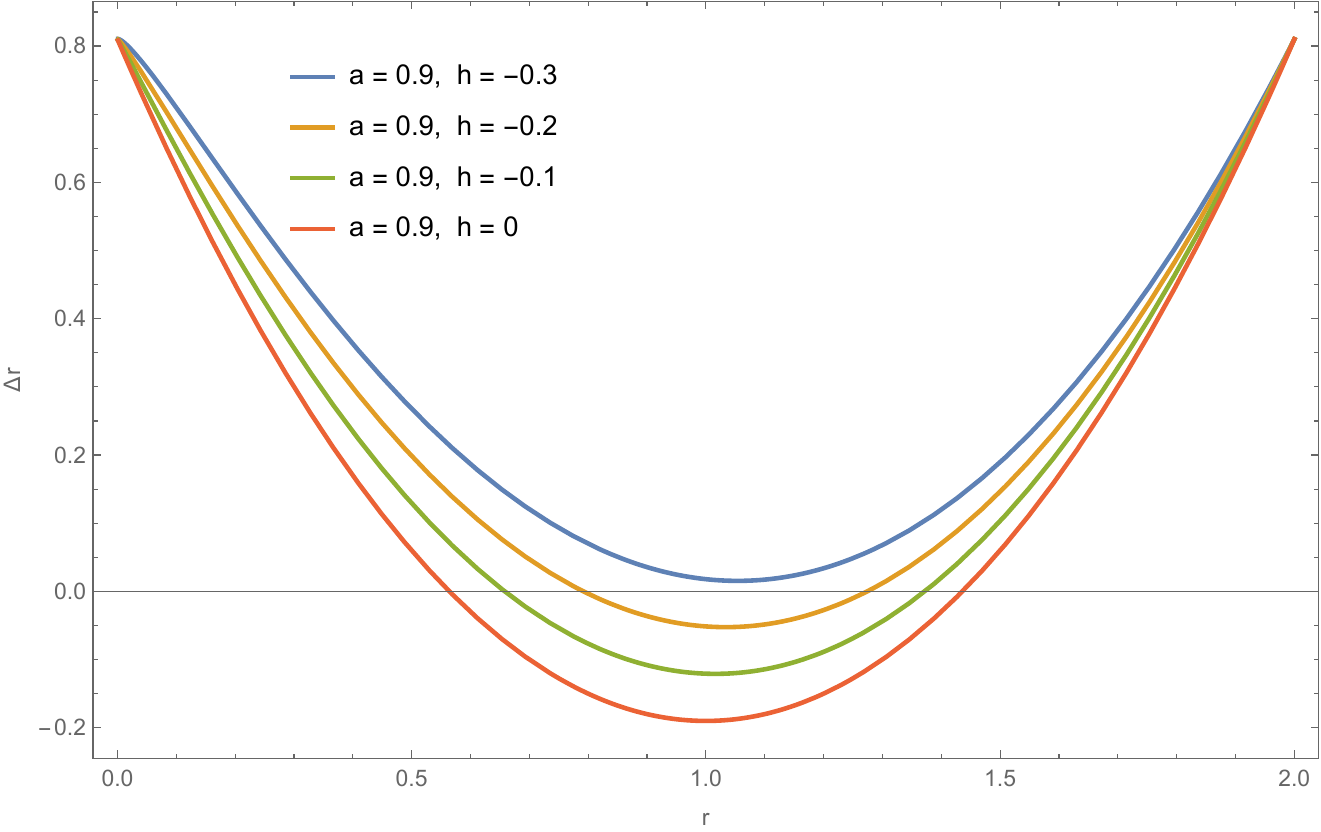}
\end{minipage}\hspace{0.005\textwidth}%
    \begin{minipage}{0.45\textwidth}
        \centering
    \includegraphics[width=\linewidth]{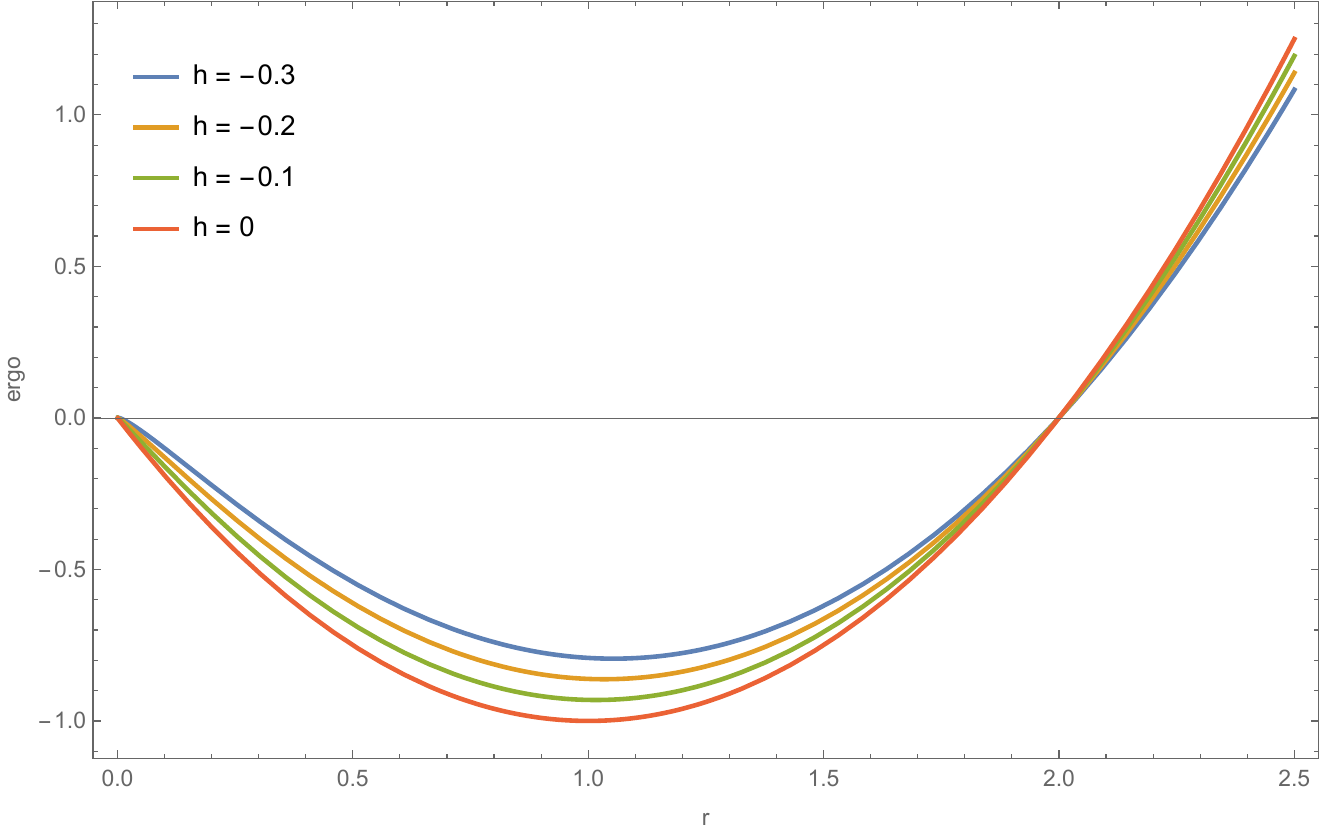}
    \end{minipage}
    \caption{The $\Delta(r)$ (left panel) and $\Delta(r)-a^2$ (right panel) for different values of the scalar hair parameter $h$. The zeros of $\Delta(r)$ correspond to the event horizons, while those of $\Delta(r)-a^2$ represent the static limit surfaces on the equatorial plane.}
    \label{fig:my-two-figures}
\end{figure}

To further investigate the effects of the hair parameter $h$ on the horizons and the ergosphere boundary, Fig. \ref{fig:my-two-figures} shows $\Delta=r^2-2Mr+a^2+hr\ln[r/(2M)]$ and $\Delta=r^2-2Mr+hr\ln[r/(2M)]$ as functions of the radial coordinate $r$ for different values of $h$. The intersections of the curves with the horizontal axis in the left panel correspond to the event horizons, while those in the right panel represent the static limit surfaces on the equatorial plane. As shown in the left panel, for a fixed spin parameter, $\Delta(r)$ increases in the region $r<2M$ as the scalar hair parameter $h$ becomes more negative, causing the two horizon radii to approach each other. At a critical value of $h$, the two horizons merge. As $h$ decreases further, the equation no longer admits positive real roots, indicating the absence of an event horizon and the possible emergence of a naked singularity. This behavior demonstrates that the scalar hair parameter $h$ can significantly affect the horizon and the existence conditions of rotating hairy black holes. In contrast, all curves in the right panel pass through the common zero at $r=2M$. This behavior follows from the fact that the static limit equation on the equatorial plane is independent of the spin parameter $a$ and always admits $r=2M$ as a root. As a result, for parameter values corresponding to black holes with an event horizon, the outer boundary of the ergosphere on the equatorial plane remains at $r=2M$, regardless of the value of the scalar hair parameter $h$. Nevertheless, since the event horizon depends on the scalar hair parameter, the radial thickness of the ergosphere varies with $h$.

We now derive the geodesic equations in the rotating hairy Horndeski black hole spacetime. The motion of a test particle can be described by the Lagrangian
\begin{equation}
\mathcal{L}=\frac{1}{2}g_{\mu\nu}\dot{x}^{\mu}\dot{x}^{\nu},
\end{equation}
where $\dot{x}^{\mu}=dx^{\mu}/d\lambda$ and $\lambda$ is an affine parameter along the geodesic. For massive particles, we choose $\lambda$ to be the proper time $\tau$, whereas null geodesics are parametrized by an affine parameter. The normalization condition is given by $g_{\mu\nu}\dot{x}^{\mu}\dot{x}^{\nu}=-\varepsilon$, where $\varepsilon=1$ for timelike geodesics and $\varepsilon=0$ for null geodesics. Consequently, the Lagrangian satisfies $\mathcal{L}=-\varepsilon/2$.

The stationarity and axisymmetry of the spacetime imply the conservation of energy and axial angular momentum, given by
\begin{equation}
E=-p_t=-\frac{\partial\mathcal{L}}{\partial\dot{t}}
=-\left(g_{tt}\dot{t}+g_{t\varphi}\dot{\varphi}\right),
\end{equation}
\begin{equation}
L_z=p_\varphi=\frac{\partial\mathcal{L}}{\partial\dot{\varphi}}
=g_{t\varphi}\dot{t}+g_{\varphi\varphi}\dot{\varphi}.
\end{equation}
where $E$ and $L_z$ are the conserved energy and axial angular momentum, respectively. Equivalently, these conservation relations can be written as
\begin{equation}
g_{tt}\dot{t}+g_{t\varphi}\dot{\varphi}=-E,
\qquad
g_{t\varphi}\dot{t}+g_{\varphi\varphi}\dot{\varphi}=L_z.
\end{equation}
Solving these equations for $\dot{t}$ and $\dot{\varphi}$, we obtain
\begin{equation}
\dot{t}
=\frac{E g_{\varphi\varphi}+L_z g_{t\varphi}}
{g_{t\varphi}^{2}-g_{tt}g_{\varphi\varphi}},
\label{eq:tdot}
\end{equation}
\begin{equation}
\dot{\varphi}
=-\frac{E g_{t\varphi}+L_z g_{tt}}
{g_{t\varphi}^{2}-g_{tt}g_{\varphi\varphi}}.
\label{eq:phidot}
\end{equation}
Substituting the metric components into the above expressions yields
\begin{equation}
\dot{t}
=\frac{\left[(r^2+a^2)^2-\Delta a^2\sin^2\theta\right]E
-a(r^2+a^2-\Delta)L_z}{\Sigma\Delta},
\end{equation}
\begin{equation}
\dot{\varphi}
=\frac{a(r^2+a^2-\Delta)E
+\left(\Delta-a^2\sin^2\theta\right)L_z/\sin^2\theta}
{\Sigma\Delta}.
\end{equation}
To further investigate particle motion in this spacetime, we employ the Hamilton-Jacobi equation. The Hamilton-Jacobi equation for geodesic motion reads
\begin{equation}
\frac{\partial S}{\partial\lambda}
+\frac{1}{2}g^{\mu\nu}
\frac{\partial S}{\partial x^\mu}
\frac{\partial S}{\partial x^\nu}=0,
\end{equation}
where $S$ is Hamilton's principal function and $p_\mu=\partial S/\partial x^\mu$ is the canonical four momentum. Using the normalization condition
\begin{equation}
g^{\mu\nu}
\frac{\partial S}{\partial x^\mu}
\frac{\partial S}{\partial x^\nu}=-\varepsilon,
\end{equation}
the Hamilton-Jacobi equation can be separated by adopting the ansatz
\begin{equation}
S=\frac{\varepsilon}{2}\lambda-Et
+L_z\varphi+S_r(r)+S_\theta(\theta),
\end{equation}
and $S_r$ and $S_\theta$ are functions of the radial and polar coordinates. Substituting this ansatz into the Hamilton-Jacobi equation and separating the radial and angular dependencies yields a separation constant $Q$, known as the Carter constant. The resulting radial and polar equations of motion can be written as
\begin{equation}
\Sigma^2\dot{r}^{2}=\mathcal{R}(r),
\end{equation}
\begin{equation}
\Sigma^2\dot{\theta}^{2}=\Theta(\theta),
\end{equation}
where the radial and polar effective potentials are given by
\begin{equation}
\mathcal{R}(r)
=\left[(r^2+a^2)E-aL_z\right]^2
-\Delta\left[\varepsilon r^2+Q+(aE-L_z)^2\right],
\end{equation}
\begin{equation}
\Theta(\theta)
=Q+a^2(E^2-\varepsilon)\cos^2\theta
-L_z^2\cot^2\theta.
\end{equation}

Next, we consider circular geodesic motion in the equatorial plane. The radius of the circular photon orbit is determined by
\begin{equation}
\mathcal{R}(r_{ph})=0,
\qquad
\mathcal{R}'(r_{ph})=0,
\end{equation}
with $\varepsilon=0$. For massive particles, the radius of the innermost stable circular orbit (ISCO) is determined by
\begin{equation}
\mathcal{R}(r_{ISCO})=0,
\qquad
\mathcal{R}'(r_{ISCO})=0,
\qquad
\mathcal{R}''(r_{ISCO})=0,
\end{equation}
with $\varepsilon=1$, where primes denote derivatives with respect to $r$. For rotating Hairy Horndeski black holes, the two sets of circular-orbit conditions generally admit two branches, corresponding to prograde and retrograde orbits. The angular momentum of a prograde orbit is aligned with the black hole spin, whereas that of a retrograde orbit is oppositely aligned with it.

In this work, we investigate magnetic reconnection and the associated energy extraction from rotating hairy Horndeski black holes based on the Comisso–Asenjo mechanism. Specifically, we consider plasma moving along prograde circular orbits in the equatorial plane. Unless otherwise stated, all subsequent analyses of particle motion are restricted to the equatorial plane. For magnetic reconnection along prograde circular orbits, we focus on the region inside the equatorial ergosphere and outside the prograde circular photon orbit. Accordingly, the radial range considered in this work is $r_{\rm ph}<r<2M$. For these equatorial circular orbits, the Keplerian angular velocity is given by
\begin{equation}
\Omega=\frac{d\varphi}{dt}
=\frac{-\partial_r g_{t\varphi}
+\sqrt{(\partial_r g_{t\varphi})^2
-(\partial_r g_{tt})(\partial_r g_{\varphi\varphi})}}
{\partial_r g_{\varphi\varphi}}.
\end{equation}
Here, the metric components and their radial derivatives are evaluated at $\theta=\pi/2$.

\section{Magnetic Reconnection in Circular Orbits}
\label{Circular}

Magnetic fields are generally present in the vicinity of rotating black holes, and observational results provide important evidence for magnetic field structures on horizon scales \cite{EventHorizonTelescope:2021bee,EventHorizonTelescope:2025vum}. In the plasma environment surrounding a rotating black hole, frame dragging can distort the magnetic field configuration. Under certain magnetic field configurations, oppositely directed magnetic fields can develop on either side of the equatorial plane, leading to the formation of an equatorial current sheet. When the aspect ratio of the current sheet reaches a critical value, plasma instabilities can trigger its fragmentation \cite{Comisso:2016pyg,Comisso:2017arh}. This fragmentation produces multiple plasmoids and promotes fast magnetic reconnection, rapidly converting the stored magnetic energy into the kinetic energy of plasma particles.

Numerical simulations indicate that an X-point exists in the magnetic reconnection region, where magnetic field lines reconnect \cite{Ripperda:2020bpz,Parfrey:2018dnc}. The curved magnetic field lines formed after reconnection retract under the action of magnetic tension, thereby driving plasma outflows from the reconnection layer. Meanwhile, the frame-dragging effect induced by the rotating black hole distorts and stretches the surrounding magnetic field, and may facilitate the formation of new current sheets, thereby providing conditions for sustained magnetic reconnection. In the Comisso–Asenjo magnetic reconnection model, the plasma produced by reconnection moves in opposite directions, forming two components with different energies. Under appropriate conditions, when magnetic reconnection occurs inside the ergosphere, the decelerated component can carry negative energy, defined with respect to infinity, into the black hole, while the accelerated component can escape to infinity. According to energy conservation, the infalling negative-energy component allows the escaping component to carry away more energy than that of the initial plasma, thereby extracting rotational energy from the black hole.

To facilitate the analysis, we adopt the locally nonrotating frame associated with a zero angular momentum observer (ZAMO) \cite{Bardeen:1972fi}. In this frame, the spacetime metric takes the form
\begin{equation}
ds^2=-d\hat{t}^{2}
+\sum_{i=1}^{3}(d\hat{x}^{i})^2
=\eta_{\mu\nu}\,d\hat{x}^{\,\mu}d\hat{x}^{\,\nu}.
\label{eq:zamo-line-element}
\end{equation}
where
\begin{equation}
d\hat{t}=\alpha\,dt,
\qquad
d\hat{x}^{\,i}
=\sqrt{g_{ii}}\,dx^i-\alpha\beta^i\,dt.
\label{eq:zamo-coordinates}
\end{equation}
where the lapse function $\alpha$ and the azimuthal component of the shift vector $\beta^\varphi$ are defined as
\begin{equation}
\beta^\varphi
=\frac{\sqrt{g_{\varphi\varphi}}\,\omega^\varphi}{\alpha},
\qquad
\alpha
=\left(-g_{tt}
+\frac{g_{t\varphi}^2}{g_{\varphi\varphi}}\right)^{1/2},
\qquad
\omega^\varphi
=-\frac{g_{t\varphi}}{g_{\varphi\varphi}}.
\label{eq:zamo-lapse-shift}
\end{equation}
Here, $\omega^\varphi$ denotes the angular velocity of the ZAMO. In addition, the Keplerian velocity of a particle measured in the ZAMO frame is given by
\begin{equation}
\hat{v}_{K}
=\frac{\sqrt{g_{\varphi\varphi}}\,\Omega
-\alpha\beta^\varphi}{\alpha}.
\label{eq:zamo-keplerian-velocity}
\end{equation}
Within the single-fluid approximation, the total energy-momentum tensor of the plasma is given by \cite{Blandford:1977ds}
\begin{equation}
T^{\mu\nu}
= p\,g^{\mu\nu}
+ w\,u^\mu u^\nu
+ F_{\sigma}{}^{\mu}F^{\sigma\nu}
-\frac{1}{4}g^{\mu\nu}F_{\alpha\beta}F^{\alpha\beta}.
\label{eq:energy-momentum-tensor}
\end{equation}
Here, $w$, $p$, $u^\mu$, and $F^{\mu\nu}$ denote the plasma enthalpy density, pressure, four-velocity, and electromagnetic field tensor, respectively. Magnetic reconnection converts magnetic-field energy into the kinetic energy of the plasma. Under the assumption of sufficiently efficient magnetic reconnection, the electromagnetic contribution to the total energy density at infinity can be neglected compared with the hydrodynamic contribution. Furthermore, assuming that the plasma is adiabatic and incompressible, the energies per unit enthalpy at infinity of the accelerated and decelerated plasma components are given by \cite{Comisso:2020ykg}
\begin{equation}
e_{\pm}^{\infty}
=
\alpha\hat{\gamma}_{K}
\Bigg[
(1+\beta^{\varphi}\hat{v}_{K})\sqrt{1+\sigma}
\pm \cos\xi\,(\beta^{\varphi}+\hat{v}_{K})\sqrt{\sigma}
-\frac{1}{4}
\frac{
\sqrt{1+\sigma}
\mp \cos\xi\,\hat{v}_{K}\sqrt{\sigma}
}{
\hat{\gamma}_{K}^{\,2}
\left(
1+\sigma-\cos^{2}\xi\,\hat{v}_{K}^{\,2}\sigma
\right)
}
\Bigg].
\label{eq:energy-at-infinity}
\end{equation}
where $\xi$ is the orientation angle of the plasma outflow relative to the azimuthal direction in the local rest frame,
and $\sigma=B^2/w$ is the plasma magnetization parameter. The Lorentz factor associated with the Keplerian velocity $\hat{v}_{K}$ is given by
\begin{equation}
\hat{\gamma}_{K}
=\frac{1}{\sqrt{1-\hat{v}_{K}^{\,2}}}.
\label{eq:lorentz-factor-keplerian}
\end{equation}
The reconnection outflow velocity in the local rest frame is determined by the plasma magnetization and is given by
\begin{equation}
v_{\mathrm{out}}
=\sqrt{\frac{\sigma}{1+\sigma}},
\label{eq:outflow-velocity}
\end{equation}
with the corresponding Lorentz factor
\begin{equation}
\gamma_{\mathrm{out}}
=\frac{1}{\sqrt{1-v_{\mathrm{out}}^2}}
=\sqrt{1+\sigma}.
\label{eq:lorentz-factor-outflow}
\end{equation}
Furthermore, for a relativistically hot plasma, the enthalpy density
satisfies $w=4p$. Following the Penrose process \cite{Penrose1969Collapse}, energy extraction via magnetic reconnection requires the following two conditions
\cite{Comisso:2020ykg}
\begin{equation}
e_-^\infty<0,
\qquad
\Delta e_+^\infty
\equiv e_+^\infty
-\left[1-\frac{\Gamma}{4(\Gamma-1)}\right]>0,
\label{eq:energy-extraction-conditions}
\end{equation}
where $\Gamma$ is the adiabatic index. For a relativistically
hot plasma, we take $\Gamma=4/3$, yielding
$\Delta e_+^\infty=e_+^\infty$. Thus, the energy-extraction
conditions reduce to
\begin{equation}
e_-^\infty<0,
\qquad
e_+^\infty>0.
\end{equation}

\begin{figure}[htbp]
    \centering
\includegraphics[width=0.65\textwidth]{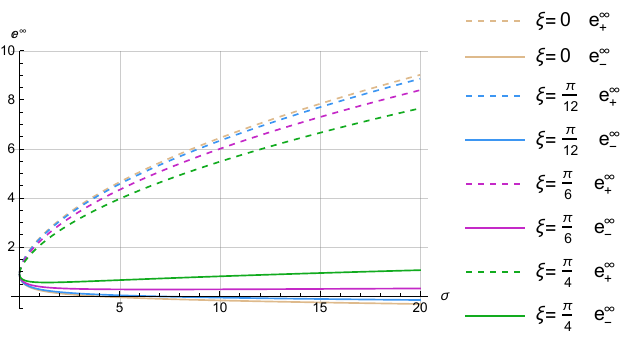}
    \caption{Variation of $e_{+}^{\infty}$ and $e_{-}^{\infty}$ with the magnetization parameter $\sigma$ for different orientation angles $\xi$. Here we fix $a=0.9$, $h=-0.05$, and $r=1.7$.}
    \label{fig:magnetization-curves}
\end{figure}

To investigate the effects of the magnetization parameter and the orientation angle on energy extraction, Fig. \ref{fig:magnetization-curves} shows the variation of the energies at infinity of the accelerated and decelerated plasma components with the magnetization parameter $\sigma$ for different values of the orientation angle $\xi$. As shown in Fig. \ref{fig:magnetization-curves}, the energy at infinity of the accelerated component $e_+^\infty$ continuously increases with increasing $\sigma$. In addition, the dependence of the decelerated component's energy $e_-^\infty$ on $\sigma$ varies with the orientation angle. For relatively small values of $\xi$, $e_-^\infty$ decreases as $\sigma$ increases, making the negative energy condition easier to satisfy. The orientation angle also affects the two plasma components differently. As $\xi$ increases, $e_+^\infty$ decreases, while $e_-^\infty$ increases. Consequently, a larger orientation angle not only reduces the energy carried by the accelerated component but also makes it more difficult for the decelerated component to attain negative energy. In view of the energy extraction conditions discussed above, larger magnetization and smaller orientation angles are generally more favorable for energy extraction via magnetic reconnection.

\begin{figure}[htbp]
    \centering
    \begin{minipage}{0.45\textwidth}
        \centering
    \includegraphics[width=\linewidth]{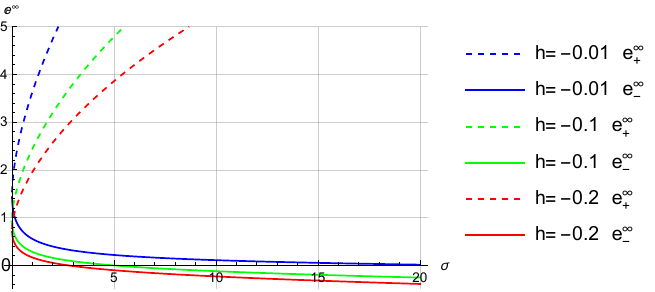}
        \par\smallskip
        (a) $a=0.9, r=1.6$
\end{minipage}\hspace{0.01\textwidth}%
    \begin{minipage}{0.45\textwidth}
        \centering
    \includegraphics[width=\linewidth]{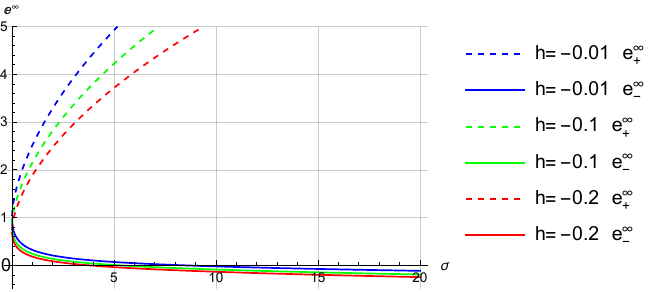}
        \par\smallskip
        (b) $a=0.9, r=1.7$
    \end{minipage}
    \caption{Variation of $e_{+}^{\infty}$ and $e_{-}^{\infty}$ with the magnetization parameter $\sigma$ for different values of the hair parameter $h$.}
    \label{fig:fig3}
\end{figure}

We further investigate the influence of the hair parameter $h$ on magnetic reconnection and energy extraction. Fig. \ref{fig:fig3} presents the dependence of the energies at infinity of the accelerated and decelerated plasma components on the magnetization parameter $\sigma$ for different values of the hair parameter $h$. Figs \ref{fig:fig3}(a) and 3(b) correspond to reconnection sites at $r=1.6$ and $r=1.7$, respectively. In both panels, the energy at infinity of the accelerated component $e_+^\infty$ increases with increasing $\sigma$, whereas that of the decelerated component $e_-^\infty$ decreases. This behavior is consistent with the trends observed in Fig. \ref{fig:magnetization-curves} for relatively small orientation angles. At a fixed value of $\sigma$, both $e_+^\infty$ and $e_-^\infty$ decrease as the hair parameter $h$ decreases. According to the energy extraction conditions discussed above, decreasing $h$ lowers the energy at infinity of the decelerated component, thereby making it easier to satisfy the negative-energy condition $e_-^\infty<0$. Although the energy of the accelerated component also decreases, it remains positive throughout the parameter range considered. Thus, within the parameter range examined, smaller values of the hair parameter are generally more favorable for satisfying the conditions for energy extraction via magnetic reconnection. A comparison of Figs. \ref{fig:fig3}(a) and \ref{fig:fig3}(b) further shows that, although the overall dependence of the plasma energies on the magnetization and hair parameters follows similar trends at the two reconnection sites, their specific values and rates of variation differ. This indicates that magnetic reconnection and the associated energy extraction depend not only on the scalar hair parameter but also on the location of the reconnection site.

\begin{figure}[!htbp]
    \centering
    \begin{minipage}[t]{0.32\linewidth}
        \centering
    \includegraphics[width=\linewidth]{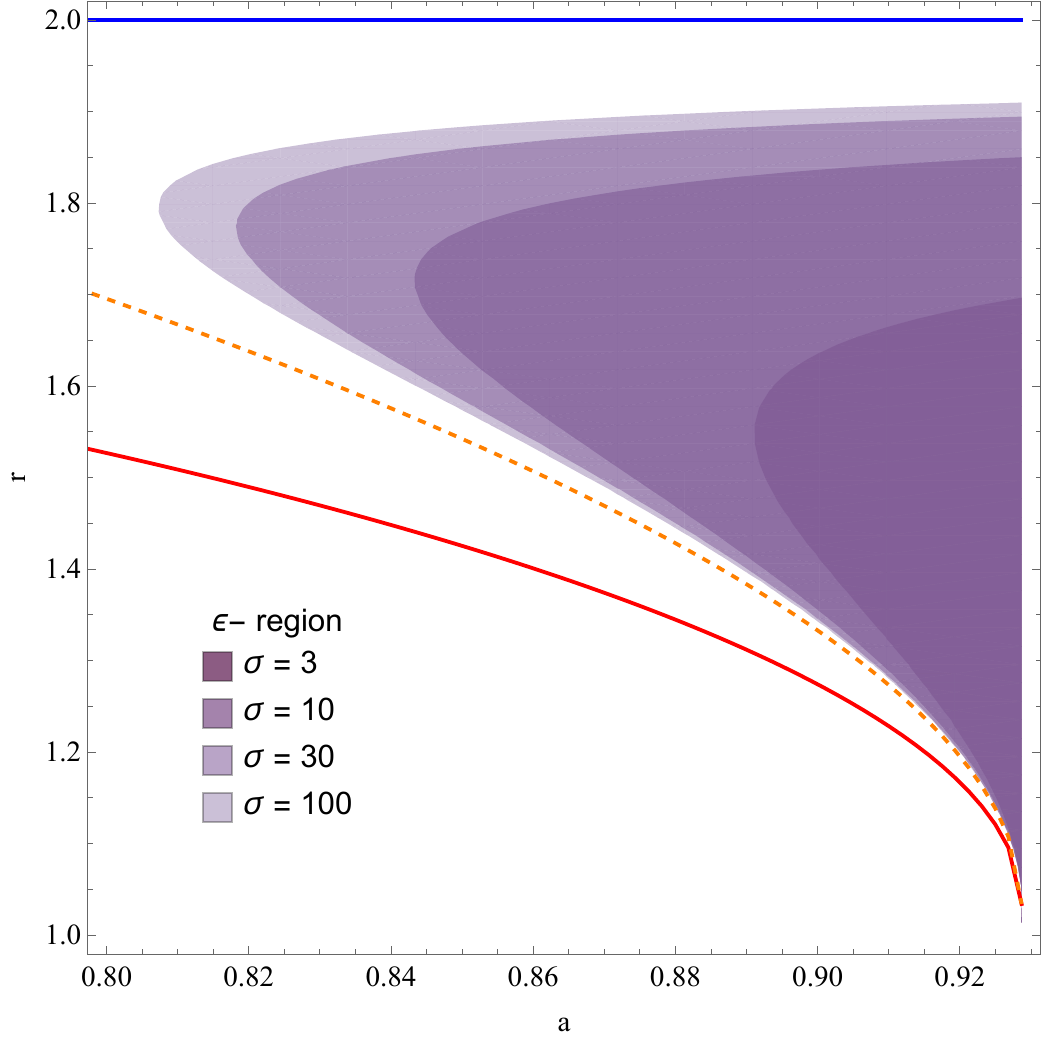}
        \par\smallskip
        {\small (a) $h=-0.2, \xi=\pi/12$}
    \end{minipage}\hfill
    \begin{minipage}[t]{0.32\linewidth}
        \centering
    \includegraphics[width=\linewidth]{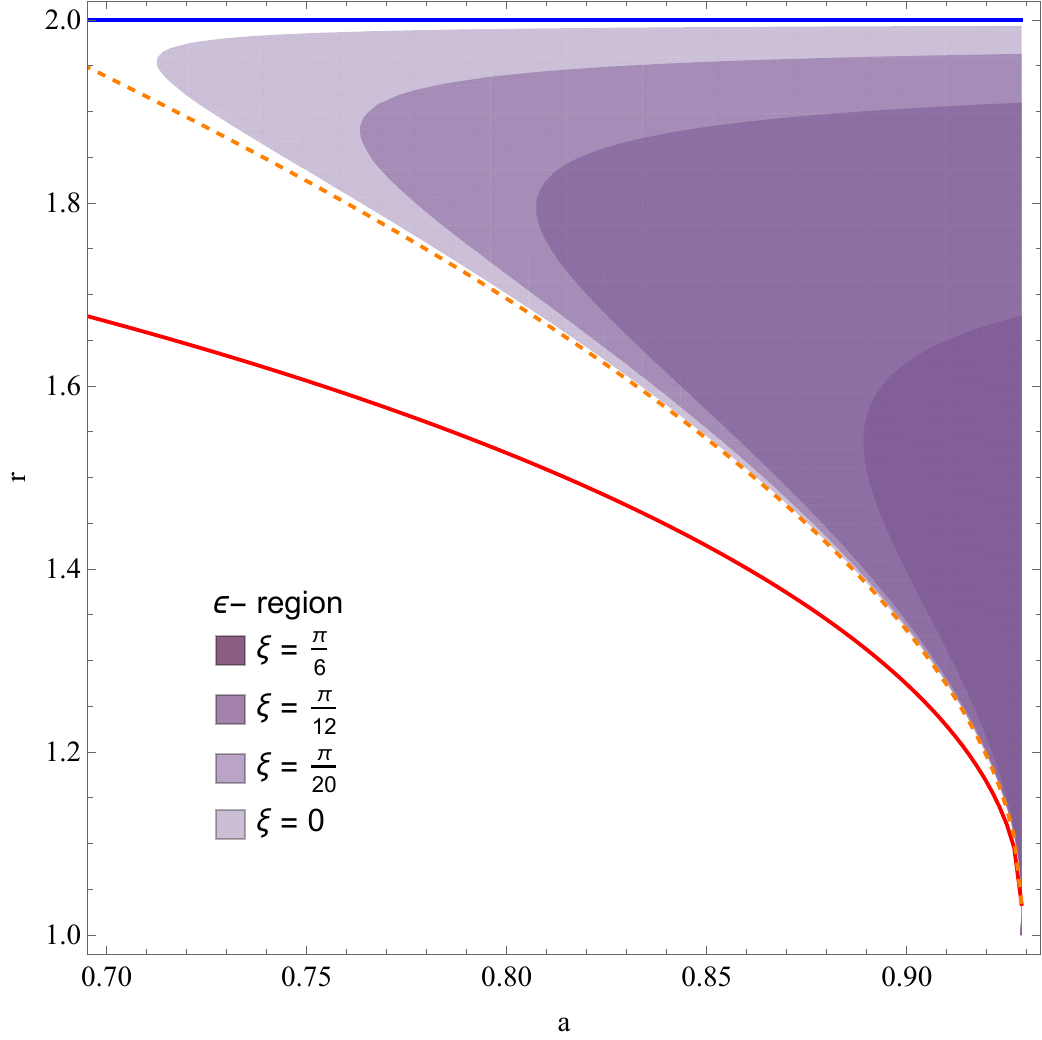}
        \par\smallskip
        {\small (b) $h=-0.2, \sigma=100$}
    \end{minipage}\hfill
    \begin{minipage}[t]{0.32\linewidth}
        \centering
    \includegraphics[width=\linewidth]{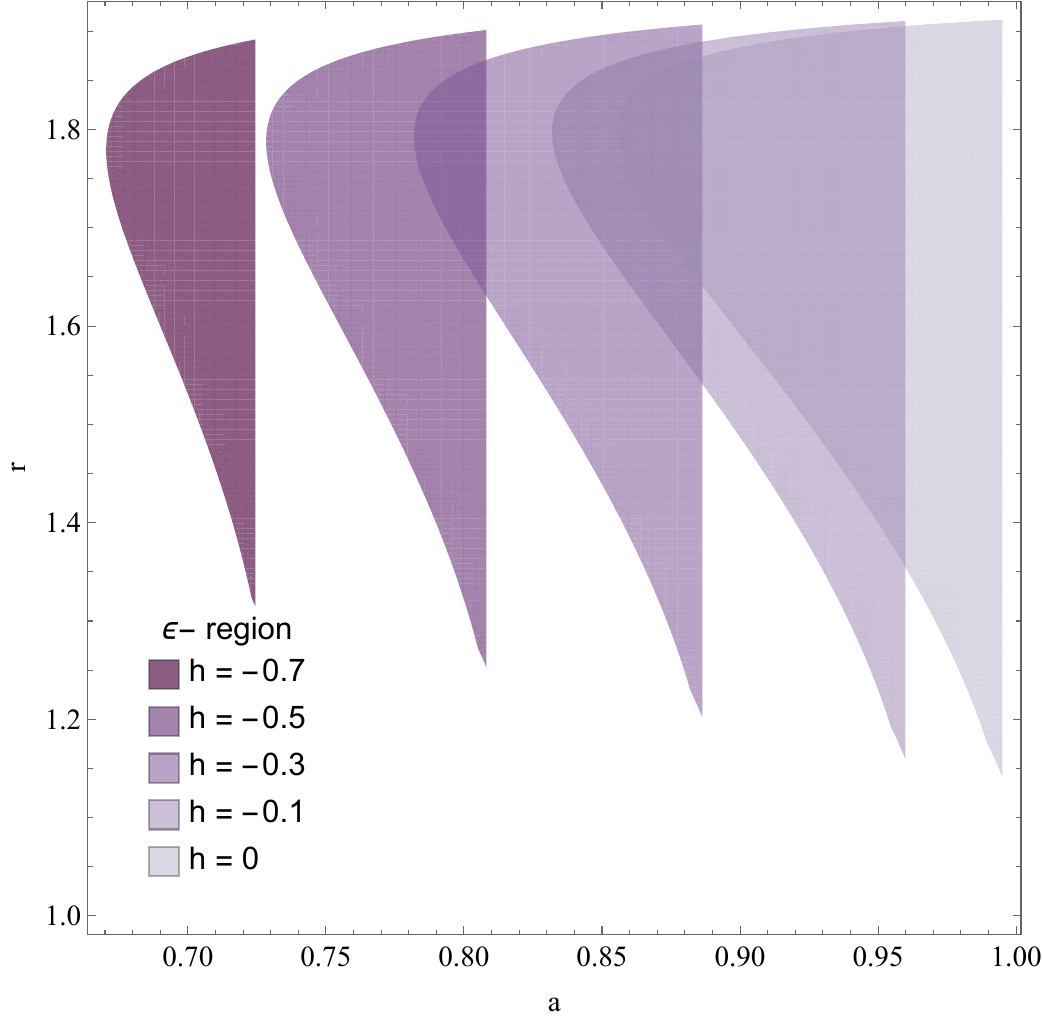}
        \par\smallskip
        {\small (c) $\xi=\pi/12, \sigma=100$}
    \end{minipage}
    \caption{Allowed regions for energy extraction from plasma on circular orbits for different magnetization parameters $\sigma$ (left panel), orientation angles $\xi$ (middle panel), and hair parameters $h$ (right panel).}
    \label{fig4}
\end{figure}

We next investigate the allowed region for energy extraction via magnetic reconnection from plasma on circular orbits around rotating hairy Horndeski black holes. According to the energy extraction conditions derived above, the accelerated component always has positive energy at infinity within the parameter range considered. Therefore, the negative energy condition $e_-^\infty<0$ for the decelerated component primarily determines the allowed region for energy extraction. Fig. \ref{fig4} shows the regions satisfying this condition in the $a-r$ parameter plane for different parameter values. The red, blue, and orange curves represent the event horizon, the outer boundary of the ergosphere on the equatorial plane, and the prograde circular photon orbit, respectively. Since variations in the hair parameter $h$ affect the locations of the event horizon, the outer boundary of the ergosphere, and the prograde circular photon orbit, these reference curves are omitted from Fig. \ref{fig4}(c) for clarity.

As shown in Figs. \ref{fig4}(a) and \ref{fig4}(b), the region satisfying the negative energy condition expands and extends toward lower black hole spin values as the magnetization parameter $\sigma$ increases or the orientation angle $\xi$ decreases. This indicates that a larger magnetization parameter $\sigma$ and a smaller orientation angle $\xi$ enlarge the parameter space in which energy extraction via magnetic reconnection can occur. Fig. \ref{fig4}(c), in turn, illustrates the influence of the hair parameter $h$ on the allowed region. As the hair parameter $h$ decreases, the allowed region shifts toward lower black hole spin values, with both the minimum and maximum spin values decreasing. Meanwhile, the overall extent of the allowed region also becomes smaller. This indicates that, although a smaller hair parameter makes it easier for the decelerated component to satisfy the negative energy condition, it simultaneously restricts the region of black hole parameter space in which energy extraction via magnetic reconnection is possible.

\begin{figure*}[htbp]
    \centering
    \begin{minipage}{0.4\textwidth}
        \centering
    \includegraphics[width=\linewidth]{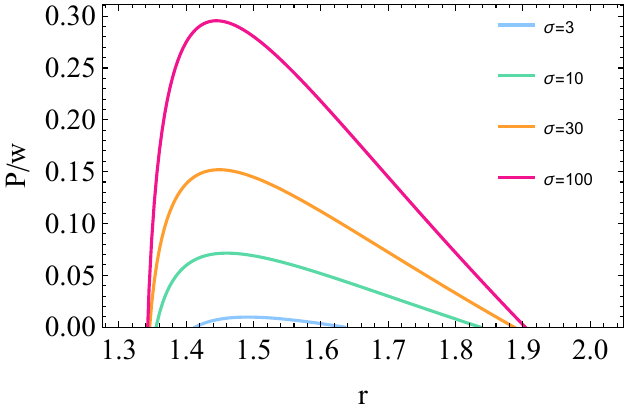}
        \centerline{(a) $a=0.9$, $h=-0.2$, $\xi=\pi/12$}
\end{minipage}\hspace{0.01\textwidth}%
    \begin{minipage}{0.4\textwidth}
        \centering
    \includegraphics[width=\linewidth]{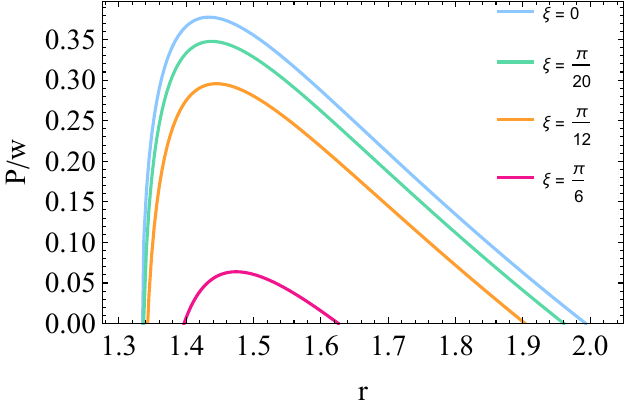}
        \centerline{(b) $a=0.9$, $h=-0.2$, $\sigma=100$}
    \end{minipage}
    \vspace{1.5em} 
    \begin{minipage}{0.4\textwidth}
        \centering
    \includegraphics[width=\linewidth]{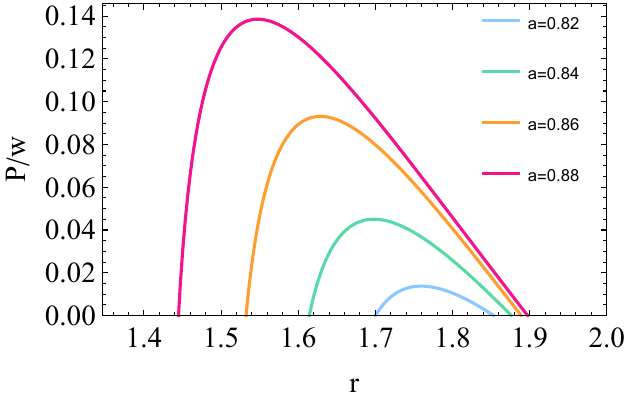}
        \centerline{(c) $h=-0.2$, $\xi=\pi/12$, $\sigma=100$}
\end{minipage}\hspace{0.01\textwidth}%
    \begin{minipage}{0.4\textwidth}
        \centering
    \includegraphics[width=\linewidth]{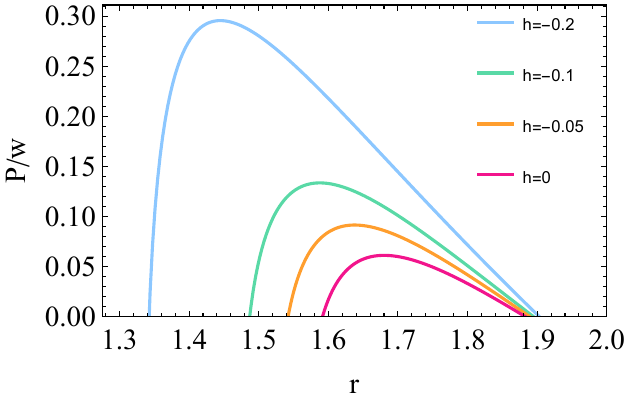}
        \centerline{(d) $a=0.9$, $\xi=\pi/12$, $\sigma=100$}
    \end{minipage}
    \caption{Variation of the energy extraction power per unit enthalpy density $P/w$ with the radial coordinate $r$ of the dominant X-point for plasma on circular orbits.}
    \label{fig:fig5}
\end{figure*}

We next investigate the power of energy extraction associated with magnetic reconnection, which is given by \cite{Comisso:2020ykg}
\begin{equation}
P=-e_-^\infty w A_{\mathrm{in}}U_{\mathrm{in}}.
\label{eq:energy-extraction-power}
\end{equation}
Here, $A_{\rm in}$ denotes the cross-sectional area of the inflowing plasma, and $U_{\rm in}$ is the plasma inflow velocity. For collisionless magnetic reconnection, the inflow velocity is typically taken to be $U_{\rm in}\simeq 0.1$, whereas for collisional magnetic reconnection, it is approximately $U_{\rm in}\simeq 0.01$. In this work, we consider the collisionless reconnection regime and adopt $U_{\rm in}=0.1$. The cross-sectional area of the inflow is given by\cite{Comisso:2020ykg}
\begin{equation}
A_{\mathrm{in}}\propto r_{e^+}^{\,2}-r_{\mathrm{ph}}^{\,2}.
\label{eq:inflow-area}
\end{equation}
Fig. \ref{fig:fig5} shows the radial dependence of the energy extraction power for different values of the magnetization parameter, orientation angle, black hole spin parameter, and scalar hair parameter. As shown in Fig. \ref{fig:fig5}(a), the peak power of energy extraction increases significantly with increasing magnetization parameter $\sigma$. This indicates that stronger magnetization enhances the energy extraction capability of magnetic reconnection. Fig. \ref{fig:fig5}(b) further illustrates the influence of the orientation angle $\xi$ on the power of energy extraction. As $\xi$ increases, the power of energy extraction decreases significantly, indicating that a larger orientation angle is less favorable for energy extraction via magnetic reconnection. Fig. \ref{fig:fig5}(c) shows the effect of the black hole spin parameter on the power of energy extraction. As the black hole spin parameter $a$ increases, the peak power of energy extraction rises significantly, indicating that a larger spin parameter favors enhanced energy extraction via magnetic reconnection. Finally, Fig. \ref{fig:fig5}(d) shows that the peak power of energy extraction gradually decreases as the hair parameter $h$ increases. Therefore, within the parameter range considered, smaller values of the hair parameter favor more efficient energy extraction via magnetic reconnection.

\begin{figure*}[htbp]
    \centering
    \begin{minipage}{0.4\textwidth}
        \centering
    \includegraphics[width=\linewidth]{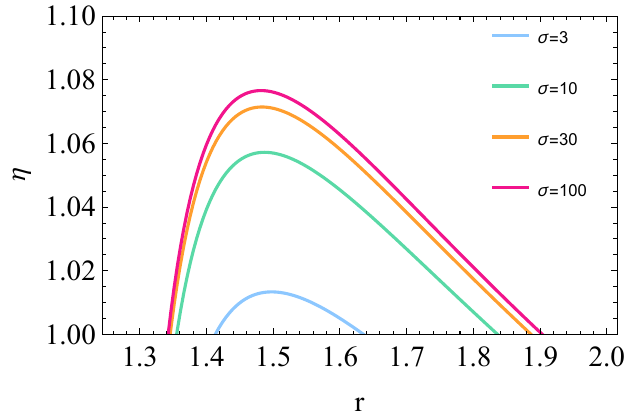}
        \centerline{(a) $a=0.9$, $h=-0.2$, $\xi=\pi/12$}
    \end{minipage}\hspace{0.01\textwidth}%
    \begin{minipage}{0.4\textwidth}
        \centering
    \includegraphics[width=\linewidth]{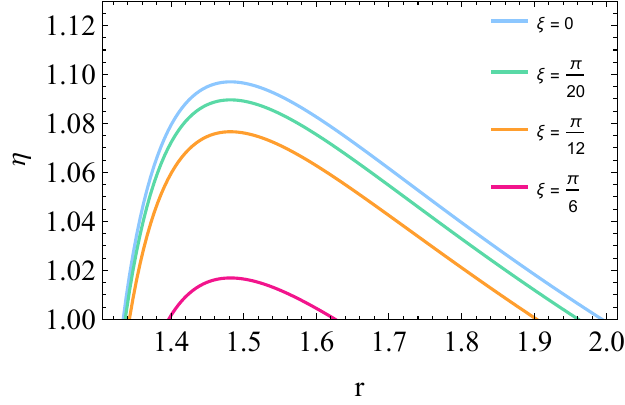}
        \centerline{(b) $a=0.9$, $h=-0.2$, $\sigma=100$}
    \end{minipage}
    \vspace{1.5em}
    \begin{minipage}{0.4\textwidth}
        \centering
    \includegraphics[width=\linewidth]{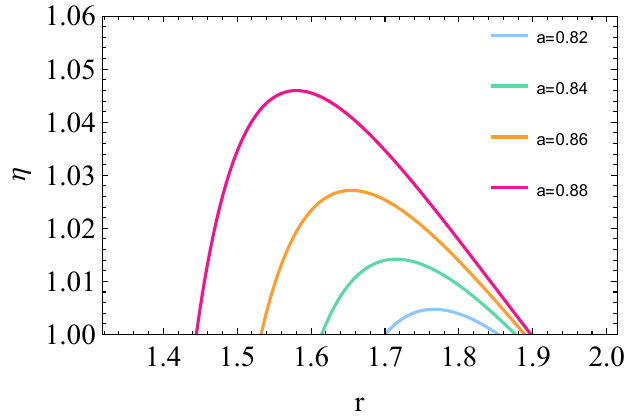}
        \centerline{(c) $h=-0.2$, $\xi=\pi/12$, $\sigma=100$}
\end{minipage}\hspace{0.01\textwidth}%
    \begin{minipage}{0.4\textwidth}
        \centering
    \includegraphics[width=\linewidth]{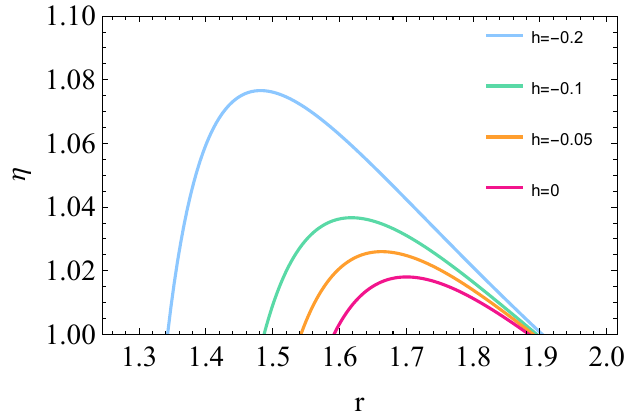}
        \centerline{(d) $a=0.9$, $\xi=\pi/12$, $\sigma=100$}
    \end{minipage}
    \caption{Variation of the energy extraction efficiency $\eta$ with the radial coordinate $r$ of the dominant X-point for plasma on circular orbits.}
    \label{fig6}
\end{figure*}

We further investigate the energy extraction efficiency of magnetic reconnection, which is defined as \cite{Comisso:2020ykg}
\begin{equation}
\eta=\frac{e_+^\infty}{e_+^\infty+e_-^\infty}.
\label{eq:extraction-efficiency}
\end{equation}
Here, $e_+^\infty$ and $e_-^\infty$ denote the energies per unit enthalpy at infinity of the accelerated and decelerated plasma components, respectively. When the decelerated component carries negative energy into the black hole, while the accelerated component has positive energy, the energy extraction efficiency exceeds unity, provided that the total initial energy of the plasma is positive. Fig. \ref{fig6} shows the radial dependence of the energy extraction efficiency for different parameter values. As shown in Fig. \ref{fig6}(a), the peak energy extraction efficiency increases significantly with increasing magnetization parameter $\sigma$, indicating that stronger magnetization favors more efficient energy extraction via magnetic reconnection. Fig. \ref{fig6}(b) illustrates the influence of the orientation angle $\xi$ on the energy extraction efficiency. As $\xi$ increases, the peak efficiency decreases significantly, indicating that a larger orientation angle suppresses energy extraction via magnetic reconnection. Meanwhile, Fig. \ref{fig6}(c) shows that the peak energy extraction efficiency increases with increasing black hole spin parameter $a$, suggesting that a larger black hole spin favors more efficient energy extraction. Furthermore, Fig. \ref{fig6}(d) demonstrates that the peak energy extraction efficiency increases as the scalar hair parameter $h$ decreases. This indicates that a smaller scalar hair parameter also favors more efficient energy extraction via magnetic reconnection.

\section{Magnetic Reconnection in Plunging Orbits}
\label{Plunging}

We now investigate magnetic reconnection along plunging trajectories, focusing on its differences from the circular orbit case discussed above. Outside the innermost stable circular orbit (ISCO), the plasma moves along stable circular orbits in the equatorial plane. Once the plasma crosses the ISCO and enters the region inside it, stable circular orbits cease to exist, and the plasma begins to plunge radially toward the black hole. In the plunging region $r_+<r<r_{\mathrm{ISCO}}$, the energy extraction efficiency and power associated with magnetic reconnection can differ significantly from those in the circular-orbit case \cite{Zeng:2025olq,Zeng:2025vjt,Shen2024PlungingReconnection}. Therefore, this section focuses on energy extraction via magnetic reconnection in the plunging region. Unlike the circular orbit case, the plasma in the plunging region possesses both radial and azimuthal velocity components. To describe its motion in this region, we adopt the ZAMO frame. In this local reference frame, the four-velocity of the plasma can be expressed as
\begin{equation}
\hat{U}^{\mu}
=\hat{\gamma}_{s}
\left\{1,\hat{v}_{s}^{(r)},0,\hat{v}_{s}^{(\phi)}\right\}
=
\left\{
\frac{E-\omega^\phi L_z}{\alpha},
\sqrt{g_{rr}}\,U^r,
0,
\frac{L_z}{\sqrt{g_{\phi\phi}}}
\right\}.
\label{eq:zamo-four-velocity-plunge}
\end{equation}
Here, $U^r=dr/d\tau$ denotes the radial component of the four velocity in Boyer-Lindquist coordinates, while $\hat{v}_{s}^{(r)}$ and $\hat{v}_{s}^{(\phi)}$ represent the radial and azimuthal velocity components of the plasma measured in the ZAMO frame, respectively. The quantity $\hat{\gamma}_{s}$ is the corresponding Lorentz factor.

Assuming that the plasma enters the plunging region from the ISCO and subsequently follows a geodesic trajectory toward the black hole, its specific energy and angular momentum are conserved throughout the plunge and retain their initial values at the ISCO, namely, $E=E(r_I)$ and $L_z=L_z(r_I)$. Under this assumption, the radial four-velocity can be determined from the geodesic equations and is given by
\begin{equation} 
U^r=\frac{dr}{d\tau}
=-\frac{
\sqrt{
\left[aL_z(r_I)-(a^2+r^2)E(r_I)\right]^2
-\Delta\left[
\varepsilon r^2+
\left(L_z(r_I)-aE(r_I)\right)^2
\right]
}
}{r^2}.
\end{equation}
The negative sign corresponds to the ingoing branch of the plasma motion toward the black hole. Since the plasma possesses a nonzero radial velocity component in the plunging region, its motion also affects the energy distribution of the two plasma components produced by magnetic reconnection. Consequently, accounting for the radial motion of the plasma, the energies per unit enthalpy of the accelerated and decelerated components measured at infinity are given by \cite{Chen2024PlungingReconnection}
\begin{equation}
e_{\pm}^{\infty} = \alpha\hat{\gamma}_{s}\gamma_{\mathrm{out}}\left[1+\beta^{\phi}\hat{v}_{s}^{(\phi)}\pm v_{\mathrm{out}}\left(\hat{v}_{s}+\beta^{\phi}\frac{\hat{v}_{s}^{(\phi)}}{\hat{v}_{s}}\right)\cos\xi\mp v_{\mathrm{out}}\beta^{\phi}\frac{\hat{v}_{s}^{(r)}}{\hat{\gamma}_{s}\hat{v}_{s}}\sin\xi\right]-\frac{\alpha}{4\hat{\gamma}_{s}\gamma_{\mathrm{out}}\left(1\pm\hat{v}_{s}v_{\mathrm{out}}\cos\xi\right)}.
\label{eq:plunging-plasmoid-energy}
\end{equation}

Here, $v_{\mathrm{out}}$ and $\gamma_{\mathrm{out}}$ denote the reconnection outflow speed and its corresponding Lorentz factor, respectively.

\begin{figure*}[htbp]
    \centering
    \begin{minipage}{0.32\textwidth}
        \centering        \includegraphics[width=\linewidth]{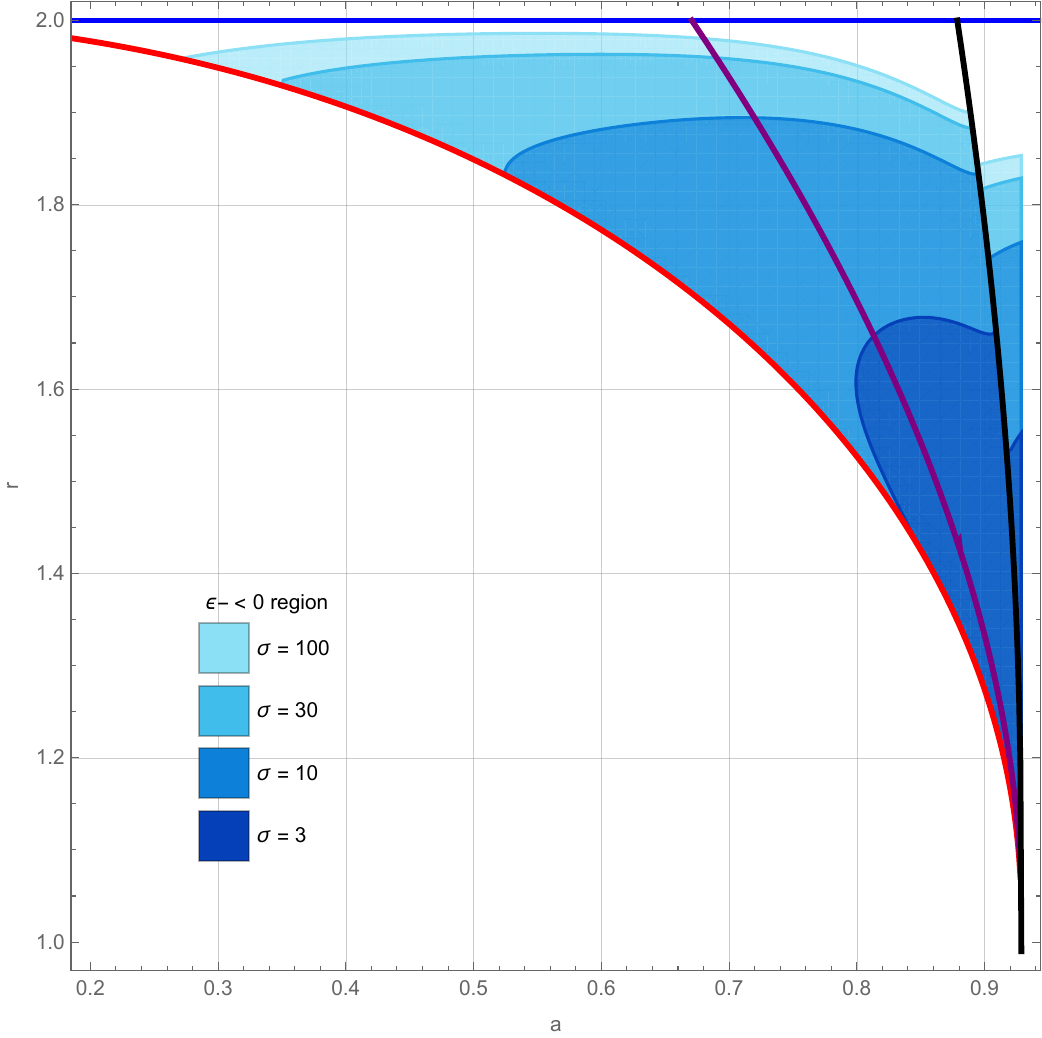}
        \centerline{(a) $h=-0.2$, $\xi=\pi/12$}
    \end{minipage}\hfill
    \begin{minipage}{0.32\textwidth}
        \centering
    \includegraphics[width=\linewidth]{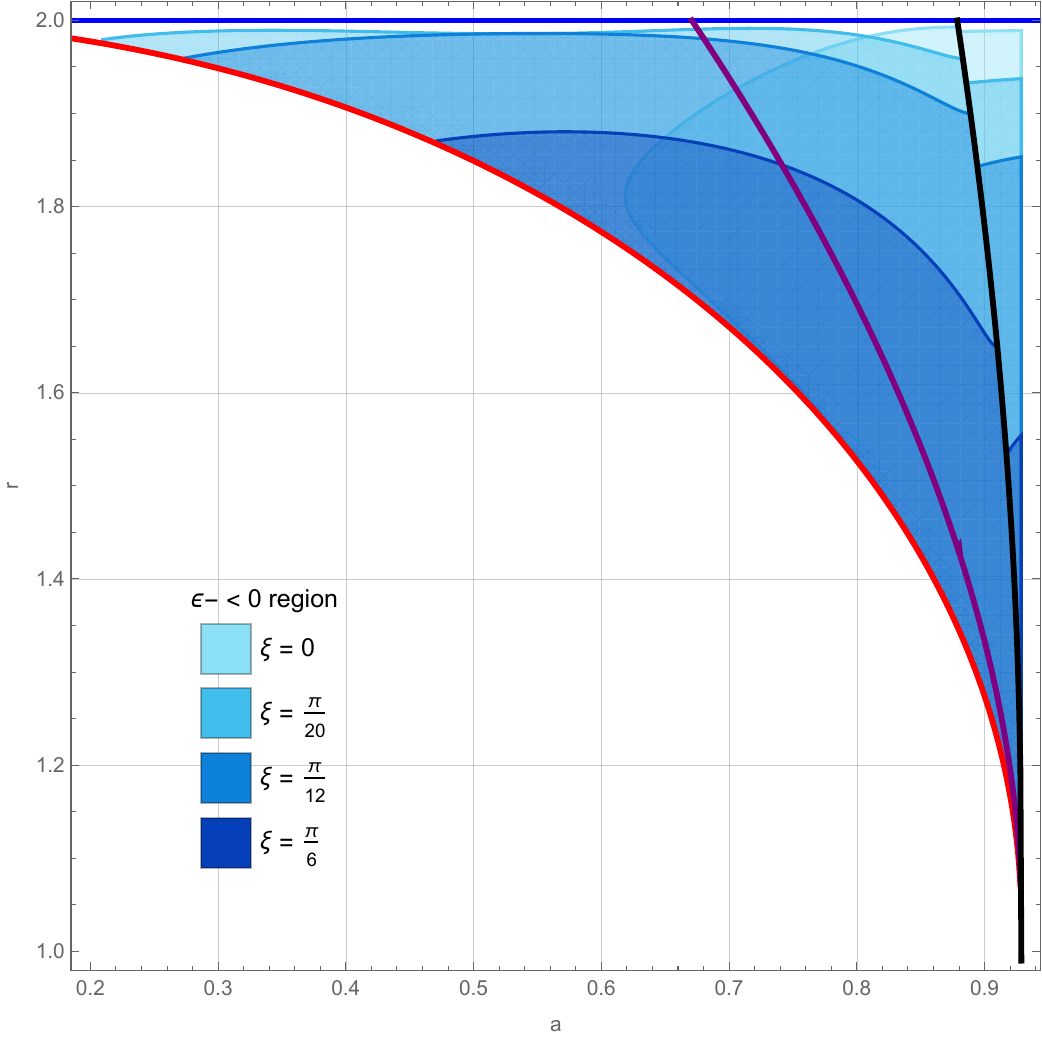}
        \centerline{(b) $h=-0.2$, $\sigma=100$}
    \end{minipage}\hfill
    \begin{minipage}{0.32\textwidth}
        \centering
    \includegraphics[width=\linewidth]{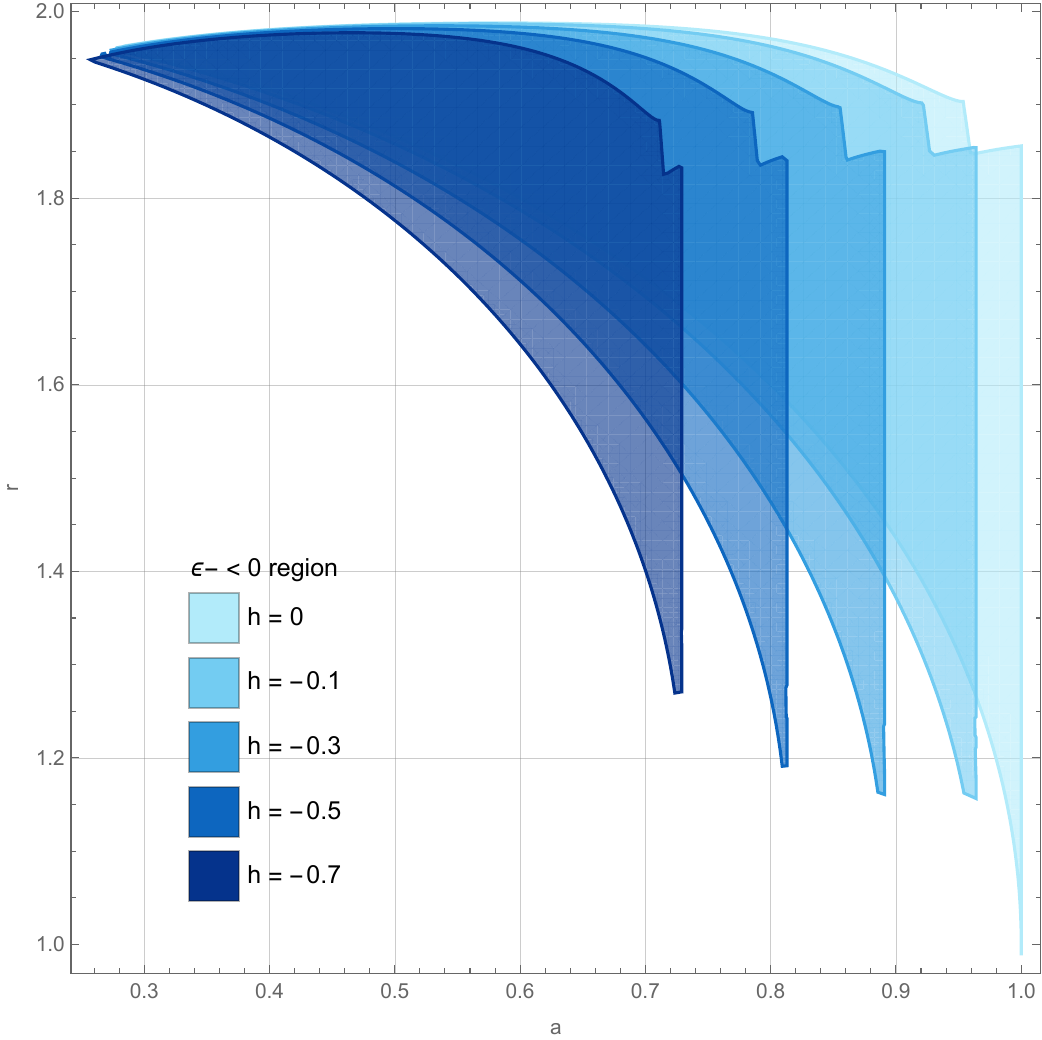}
        \centerline{(c) $\xi=\pi/12$, $\sigma=100$}
    \end{minipage}
    \caption{Allowed regions for energy extraction from plasma on plunging trajectories for different values of the magnetization parameter $\sigma$ (left panel), orientation angle $\xi$ (middle panel), and scalar hair parameter $h$ (right panel).}
    \label{fig7}
\end{figure*}

Similar to the circular orbit case, we further investigate the allowed region for energy extraction via magnetic reconnection by plasma on plunging trajectories. Fig. \ref{fig7} illustrates the distribution of the regions satisfying the energy extraction conditions in the $(a,r)$ parameter plane. The red, blue, purple, and black curves represent the event horizon, the outer boundary of the ergosphere on the equatorial plane, the prograde circular photon orbit, and the innermost stable circular orbit (ISCO), respectively.

As shown in Fig. \ref{fig7}(a), the allowed region for energy extraction gradually expands as the magnetization parameter $\sigma$ increases. This indicates that a stronger magnetization can broaden the parameter space in which energy extraction via magnetic reconnection can occur along plunging trajectories. Fig. \ref{fig7}(b) further illustrates the influence of the orientation angle $\xi$ on the allowed region. As $\xi$ increases, the allowed region gradually shrinks, indicating that a larger outflow orientation angle is less favorable for energy extraction via magnetic reconnection. Furthermore, Fig. \ref{fig7}(c) illustrates the influence of the hair parameter $h$ on the allowed region for energy extraction. As the hair parameter $h$ decreases, the allowed region shifts toward lower black hole spin values and gradually contracts, with both the minimum and maximum spin values permitting energy extraction decreasing accordingly. This trend is similar to that found in the circular orbit case, indicating that the hair parameter has a similar influence on the allowed regions for energy extraction in both orbital configurations.

Finally, a comparison between the plunging and circular orbit cases reveals that, for the same parameter values, plunging trajectories yield a larger allowed region for energy extraction in the $(a,r)$ parameter plane and permit energy extraction at substantially lower black hole spin values. This indicates that, compared with circular orbits, accounting for the radial motion of the plasma broadens the parameter space for energy extraction via magnetic reconnection, allowing energy extraction to occur even around black holes with relatively low spin.

\begin{figure}[!htbp]
    \centering
    \begin{minipage}{0.38\textwidth}
        \centering
    \includegraphics[width=\linewidth]{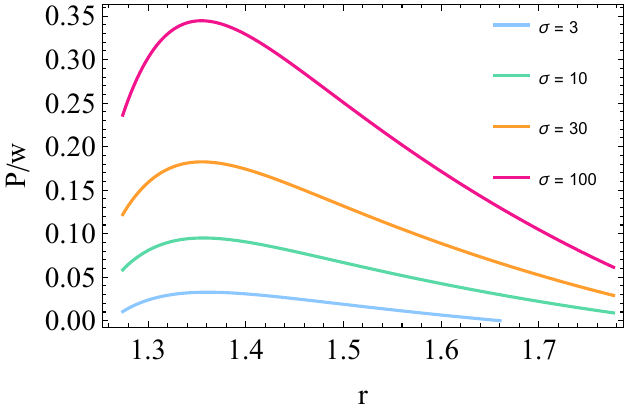}
        \centerline{(a) $a=0.9$, $h=-0.2$, $\xi=\pi/12$}    
\end{minipage}\hspace{0.01\textwidth}
    \begin{minipage}{0.38\textwidth}
        \centering
    \includegraphics[width=\linewidth]{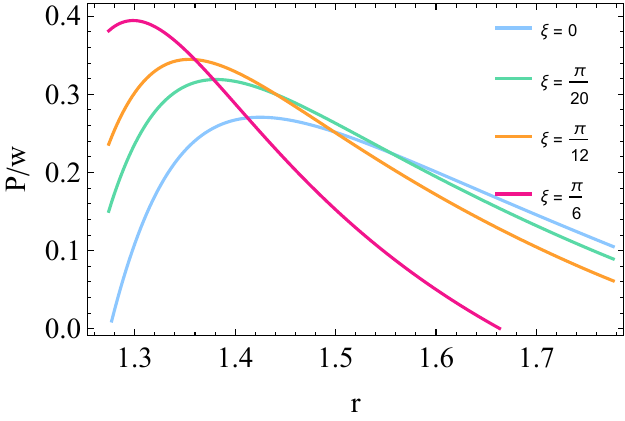}
        \centerline{(b) $a=0.9$, $h=-0.2$, $\sigma=100$}
    \end{minipage}
    \vspace{1.5em}
    \begin{minipage}{0.38\textwidth}
        \centering
    \includegraphics[width=\linewidth]{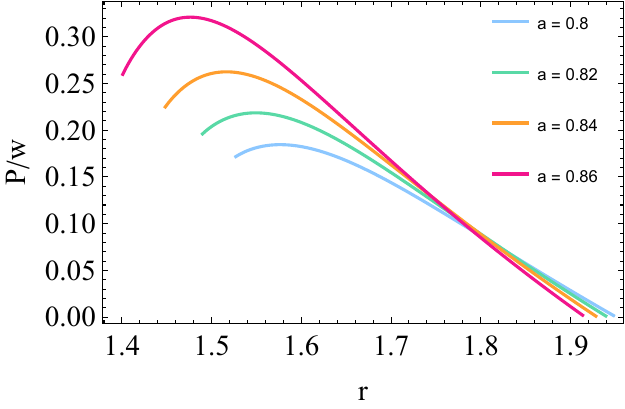}
        \centerline{(c) $h=-0.2$, $\xi=\pi/12$, $\sigma=100$}
\end{minipage}\hspace{0.01\textwidth}%
    \begin{minipage}{0.38\textwidth}
        \centering
    \includegraphics[width=\linewidth]{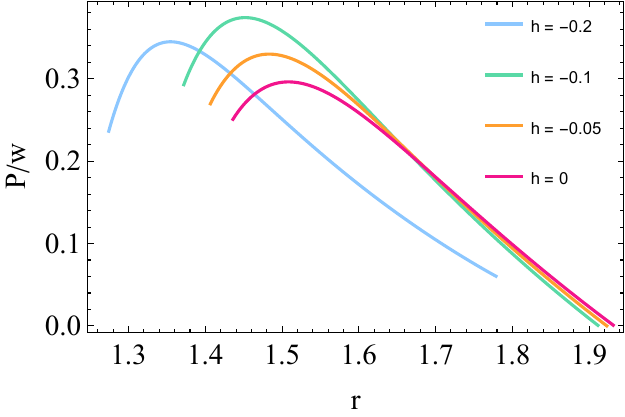}
        \centerline{(d) $a=0.9$, $\xi=\pi/12$, $\sigma=100$}
    \end{minipage}
    \caption{Variation of the energy extraction power per unit enthalpy density $P/w$ with the radial coordinate $r$ of the dominant X-point in the plunging region.}
    \label{fig8}
\end{figure}

\begin{figure}[!htbp]
    \centering
    \begin{minipage}{0.38\textwidth}
        \centering
    \includegraphics[width=\linewidth]{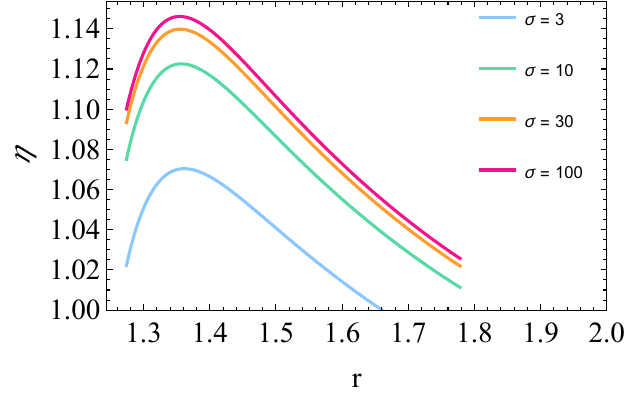}
        \centerline{(a) $a=0.9$, $h=-0.2$, $\xi=\pi/12$}
\end{minipage}\hspace{0.01\textwidth}%
    \begin{minipage}{0.38\textwidth}
        \centering
    \includegraphics[width=\linewidth]{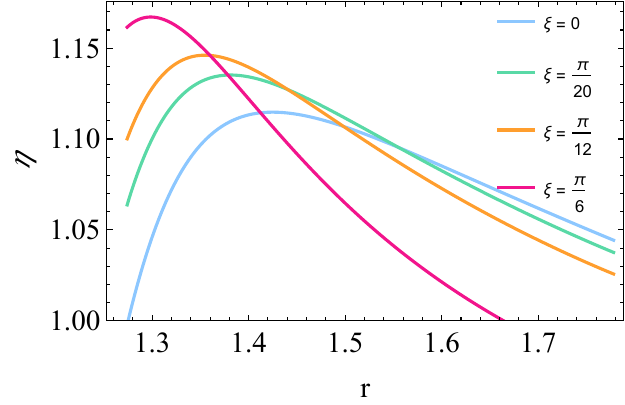}
        \centerline{(b) $a=0.9$, $h=-0.2$, $\sigma=100$}
    \end{minipage}
    \vspace{1.5em} 
    \begin{minipage}{0.38\textwidth}
        \centering
    \includegraphics[width=\linewidth]{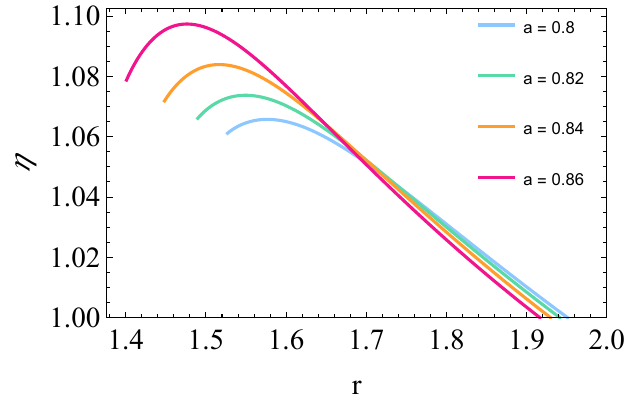}
        \centerline{(c) $h=-0.2$, $\xi=\pi/12$, $\sigma=100$}
\end{minipage}\hspace{0.01\textwidth}
    \begin{minipage}{0.38\textwidth}
        \centering
    \includegraphics[width=\linewidth]{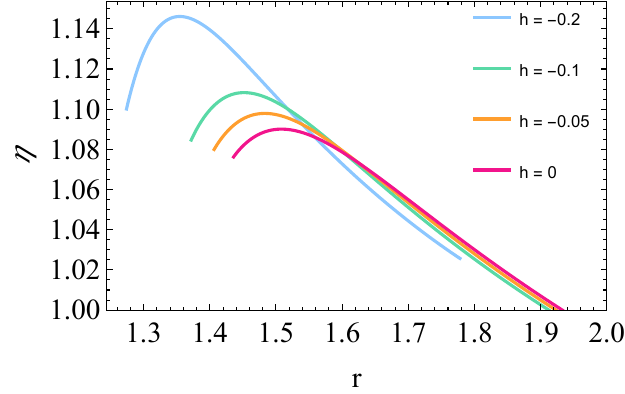}
        \centerline{(d) $a=0.9$, $\xi=\pi/12$, $\sigma=100$}
    \end{minipage}
    \caption{Variation of the energy extraction efficiency $\eta$ with the radial coordinate $r$ of the dominant X-point in the plunging region.}
    \label{fig9}
\end{figure}

As in the circular orbit case, the energy extraction power and efficiency for plunging trajectories are described by the same expressions and are therefore not repeated here. However, it should be noted that the radial extent of the magnetic reconnection region differs in the plunging orbit case, and
the cross sectional area of the inflowing plasma must be adjusted accordingly
\begin{equation}
A_{\rm in}\sim r_{min}^2-r_+^2.
\end{equation}
Here, $r_{\min}=\min(r_{\mathrm{ISCO}},r_{e+})$, with $r_{\mathrm{ISCO}}$ denotes the radius of the ISCO of massive particles and $r_{e+}$ represents the outer boundary of the ergosphere in the equatorial plane. Figs. \ref{fig8} and \ref{fig9} present the radial variations of the energy extraction power and efficiency, respectively, for different values of the magnetization parameter $\sigma$, orientation angle $\xi$, black hole spin parameter $a$, and scalar hair parameter $h$. As shown in Figs. \ref{fig8}(a) and \ref{fig9}(a), the peak values of both the energy extraction power and efficiency increase significantly with the magnetization parameter $\sigma$, indicating that stronger magnetization enhances the energy extraction capability of magnetic reconnection along plunging trajectories. Figs. \ref{fig8}(c) and \ref{fig9}(c) further show that the peak values of both quantities increase with the black hole spin parameter $a$, suggesting that a larger spin parameter favors more efficient energy extraction. In addition, as shown in Figs. \ref{fig8}(d) and \ref{fig9}(d), the peak extraction efficiency increases monotonically as the hair parameter $h$ decreases. By contrast, the peak extraction power generally increases with decreasing $h$, although the peak value for $h=-0.2$ is slightly lower than that for $h=-0.1$. This non-monotonic behavior is related to the change in the inflowing plasma cross-sectional area. According to the definition of $r_{\min}$, we have $r_{\min}=r_{e+}=2$ for $h=0$, $-0.05$, and $-0.1$, whereas $r_{\min}=r_{\mathrm{ISCO}}\approx1.77882$ for $h=-0.2$. Consequently, the change in $r_{\min}$ affects the inflowing plasma cross-sectional area, $A_{\rm in}\sim r_{\min}^2-r_+^2$, and thereby influences the extraction power. This effect partially offsets the increase in extraction power associated with decreasing $h$, which accounts for the lower peak value at $h=-0.2$ compared to that at $h=-0.1$.

It is worth noting that the dependence of energy extraction on the orientation angle $\xi$ in the plunging orbit case differs from that in the circular orbit case. As shown in Figs. \ref{fig8}(b) and \ref{fig9}(b), both the energy extraction power and efficiency exhibit more complex variations with increasing $\xi$, and their radial profiles do not follow a clear monotonic trend. This behavior contrasts with the circular orbit case, in which both quantities decrease as the orientation angle increases. This difference arises because the plasma in the plunging region possesses both radial and azimuthal velocity components. Consequently, the orientation angle affects the energy distribution of the two plasma components through both the azimuthal and radial motions of the background plasma, with the radial contribution explicitly described by the corresponding term. This indicates that the radial motion of the plunging plasma leads to a more complex dependence of energy extraction via magnetic reconnection on the outflow orientation angle. A further comparison of Figs. \ref{fig8} and \ref{fig9} with Figs. \ref{fig:fig5} and \ref{fig6}, which present the corresponding results for circular orbits, reveals that the energy extraction power and efficiency are generally higher for plunging trajectories under the same parameter conditions. This indicates that accounting for the radial plunging motion of the plasma can enhance the energy extraction capability of magnetic reconnection. In particular, the inclusion of the radial velocity component modifies the energy distribution of the two plasma components produced by reconnection, leading to distinct behaviors between the plunging and circular orbit cases in terms of energy extraction power, efficiency, and their dependence on the orientation angle.

\clearpage

\section{Introduction to the Hotspot Model and Imaging Method}
\label{Hotspot}

In the preceding sections, we have investigated magnetic reconnection in the plasma surrounding black holes and the associated energy extraction mechanisms. The plasmoids formed during magnetic reconnection can move through the black hole spacetime and produce corresponding radiation signals. To further investigate the observational signatures of these plasmoids in the strong gravity regime, we treat the plasmoids produced by magnetic reconnection as the emitting sources in the hotspot model for the subsequent imaging calculations, and examine their trajectories, the corresponding observational images and light curves.

Since the effects of the radiation mechanism on the observed images and flare characteristics are beyond the scope of this work, we do not specify the detailed emission spectrum of the hotspot. Following the approach adopted in Ref. \cite{Zhao:2025ouq}, we assume that the hotspot emission is isotropic and frequency independent, and model it as a broadband source with a flat spectrum. Furthermore, the plasmoid is approximated as an optically thin hotspot, whose spatial emissivity $j$ follows a Gaussian distribution with width $S$
\begin{equation}
J_{\nu_s}=e^{-\frac{x^2}{2S^2}}.
\label{eq:hotspot-emissivity}
\end{equation}
Here, $x$ denotes the spatial distance from the center of the hotspot, and $S$ represents the width of the Gaussian distribution.

In addition, hotspot imaging involves two main steps: tracking the motion of the hotspot and solving the radiative transfer equation along photon trajectories. First, the hotspot trajectory is obtained by numerically integrating the geodesic equations derived from the Hamilton–Jacobi formalism. Subsequently, the observed images are constructed by combining numerical backward ray tracing, radiative transfer and a fisheye camera model. Further details of the camera model can be found in Appendix B of Ref. \cite{Hu:2020usx}. We place the camera in the local frame of a ZAMO at the location of observer. The corresponding orthonormal tetrad is given in Ref. \cite{Bardeen:1972fi}
\begin{equation}
\hat{e}_{(0)}
=\frac{g_{\varphi\varphi}\partial_t-g_{t\varphi}\partial_\varphi}
{\sqrt{g_{\varphi\varphi}
\left(g_{t\varphi}^{2}-g_{\varphi\varphi}g_{tt}\right)}},
\quad
\hat{e}_{(1)}=-\frac{\partial_r}{\sqrt{g_{rr}}},
\quad
\hat{e}_{(2)}=\frac{\partial_\theta}{\sqrt{g_{\theta\theta}}},
\quad
\hat{e}_{(3)}=-\frac{\partial_\varphi}{\sqrt{g_{\varphi\varphi}}}.
\label{eq:camera-zamo-tetrad}
\end{equation}
Once the photon trajectories have been determined, the intensity on the image plane can be calculated by solving the radiative transfer equation in general relativity, which takes the form \cite{Hou:2022eev,Zeng:2025kqw,Zeng:2021dlj,Zeng:2021mok}
\begin{equation}
\frac{d}{d\lambda}
\left(\frac{I_\nu}{\nu^3}\right)
=\frac{J_\nu}{\nu^2}.
\label{eq:radiative-transfer}
\end{equation}
Here, $\lambda$ denotes the affine parameter along the null geodesic of the photon, while $I_\nu$ and $J_\nu$ represent the specific intensity and emissivity at frequency $\nu$, respectively. The photon frequency is given by $\nu=-k^\mu u_\mu$, as measured by the local observer moving with the emitting plasma, where $k^\mu$ denotes the photon's four momentum and $u^\mu$ is the four velocity of the observer. Absorption by the medium is neglected in our calculations.

With the above ray-tracing and radiative transfer calculations, a sequence of image snapshots can be obtained numerically. The photon arrival time associated with each snapshot is determined by the sum of the orbital time of the hotspot and the light-travel time from the hotspot to the observer. Furthermore, the flux centroid on the observer's image plane can be calculated for each snapshot. To quantify the flux distribution across the image plane, we follow the camera convention adopted in \cite{Hu:2020usx}. Accordingly, the incident flux received by the $(i,j)$-th pixel on the screen is given by \cite{Huang:2024wpj}
\begin{equation}
F(i,j)=I_o S_0
\cos\left[
2\arctan\left(
\frac{1}{n}\tan\frac{\alpha_{\mathrm{fov}}}{2}
\sqrt{
\left(i-\frac{n+1}{2}\right)^2
+\left(j-\frac{n+1}{2}\right)^2
}
\right)
\right].
\label{eq:pixel-flux}
\end{equation}
Here, $S_0$ denotes the area of a single pixel, $n$ represents the number of pixels along each side of the square screen, and the pixel indices satisfy $i,j\in\{1,\ldots,n\}$. The parameter $\alpha_{\mathrm{fov}}$ denotes the camera's field of view. For an image at a given time $t$, the centroid position $\vec{x}_c(t)$ on the image plane can be calculated as 
\begin{equation}
\vec{x}_c(t)=
\frac{\displaystyle\sum_{i,j}\vec{x}(i,j)F(i,j)}
{\displaystyle\sum_{i,j}F(i,j)}.
\label{eq:flux-centroid}
\end{equation}
Where, $\vec{x}(i,j)$ denotes the spatial coordinate of the $(i,j)$-th pixel on the image plane. The total flux of each image snapshot is calculated as $F(t)=\sum_{i,j}F(i,j)$ by summing the flux contributions from all pixels, where $t$ denotes the corresponding photon arrival time. With the above model and numerical framework, we can track the temporal evolution of both the flux centroid position and the total observed flux. Further details of the imaging method and its numerical implementation can be found in \cite{Hu:2025hdr,Xie2025NonKeplerian,Hu2025OCTOPUS}.

\section{Hotspot Imaging Results}
\label{Imaging}
\subsection{Observational Results with Energy Extraction}
\label{secres-sub1}

To carry out the subsequent hotspot imaging calculations, we adopt the following fiducial parameters: the magnetization parameter $\sigma=30$, the magnetic field orientation angle $\xi=\pi/20$, the observer inclination angle $\theta_0=\pi/10$, the observer azimuthal angle $\phi_0=\pi/2$, the Gaussian hotspot size $S=0.2$, and the radial coordinate of the dominant reconnection X-point $r_x=1.8$. Unless otherwise specified, these fiducial values are used throughout the subsequent calculations. For the energy extraction case, we set the spin and scalar hair parameters of the rotating hairy Horndeski black hole to $a=0.85$ and $h=-0.2$, respectively. For this parameter configuration, the outer event horizon is located at $r_+\approx 1.4254$, while the outer boundary of the ergosphere in the equatorial plane is located at $r_{e+}=2$. Since the radial coordinate of the dominant reconnection X-point satisfies $r_+<r_x<r_{e+}$. Therefore, the X-point is located inside the ergosphere of the hairy Horndeski black hole. Moreover, in the following calculations, we consider only prograde plasma trajectories.

According to the configuration of parameters above, numerical calculations yield the energies per unit enthalpy of the accelerated and decelerated plasma components at infinity as $e_+^\infty \approx 9.9166> 0$ and $e_-^\infty \approx -0.1893<0$. These results indicate that the accelerated component carries positive energy, whereas the decelerated component carries negative energy. Therefore, magnetic reconnection satisfies the basic conditions for energy extraction under the chosen parameter configuration. The negative energy component can fall into the black hole, while the positive energy component can escape to infinity, thereby extracting rotational energy from the black hole. In the following hotspot imaging calculations, the time coordinate $t$ represents the photon arrival time measured by a distant observer and is expressed in units of the gravitational timescale $r_g/c$, where $r_g=GM/c^2$ is the gravitational radius of the black hole. Accordingly, all times used in the following discussion are expressed in units of $r_g/c$. It should be noted that the photon arrival time depends not only on the orbital motion of the hotspot but also on the light travel time from the emission source to the observer.

\begin{figure*}[htbp]
    \centering
    \begin{minipage}{0.32\textwidth}
        \centering        \includegraphics[width=\linewidth]{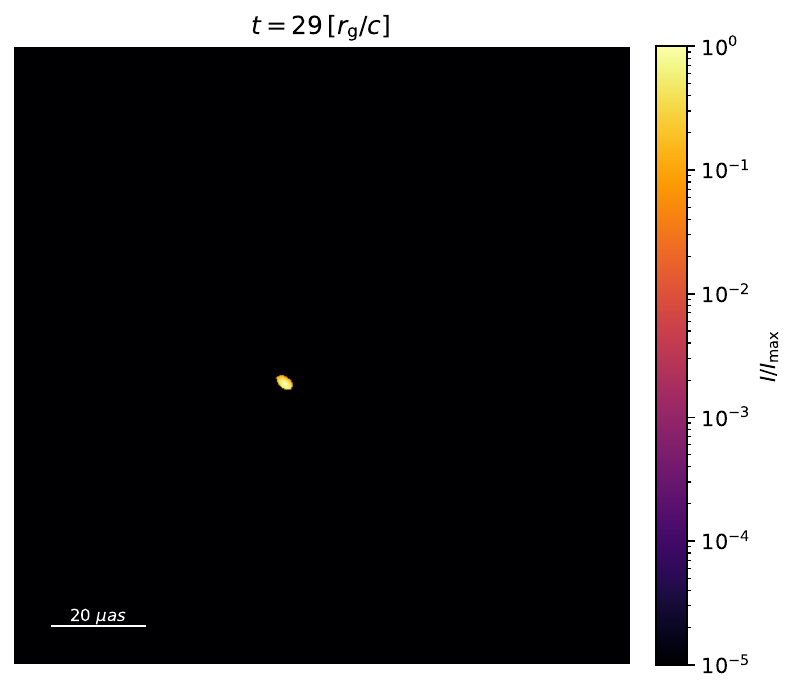}
        \centerline{$t=29,[r_g/c]$}
\end{minipage}\hspace{0.005\textwidth}%
    \begin{minipage}{0.32\textwidth}
        \centering
    \includegraphics[width=\linewidth]{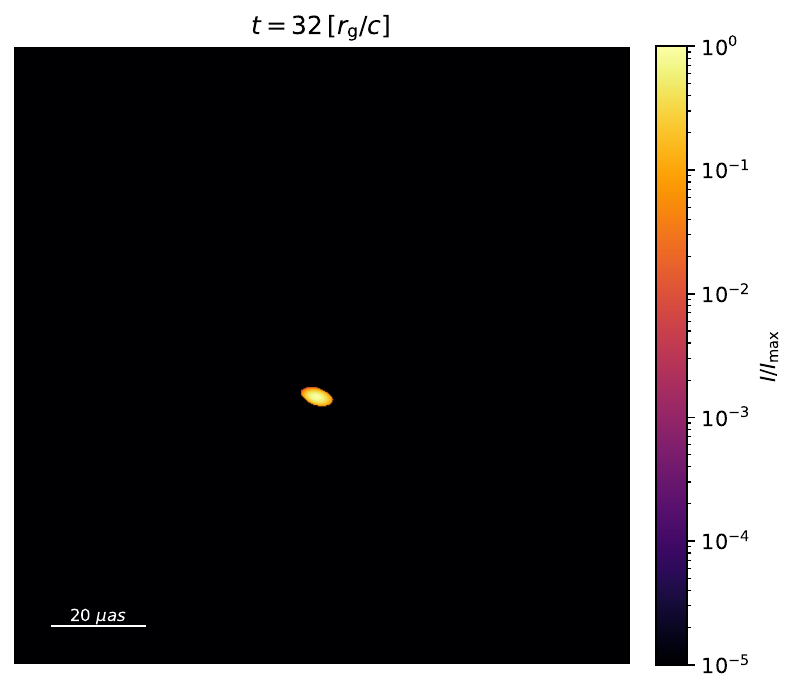}
        \centerline{$t=32\,[r_g/c]$}
\end{minipage}\hspace{0.005\textwidth}%
    \begin{minipage}{0.32\textwidth}
        \centering
    \includegraphics[width=\linewidth]{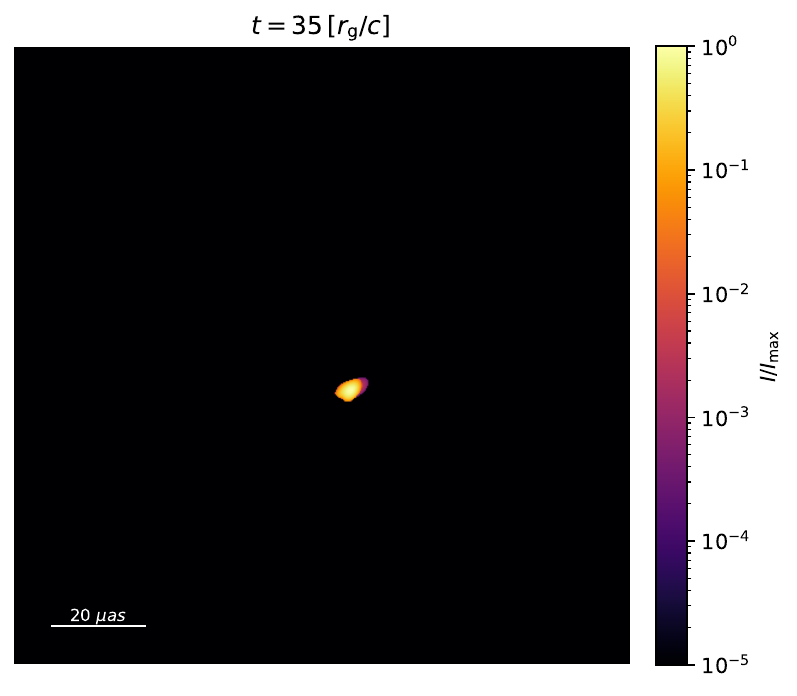}
        \centerline{$t=35\,[r_g/c]$}
    \end{minipage}\par\vspace{1em}
    \begin{minipage}{0.32\textwidth}
        \centering
    \includegraphics[width=\linewidth]{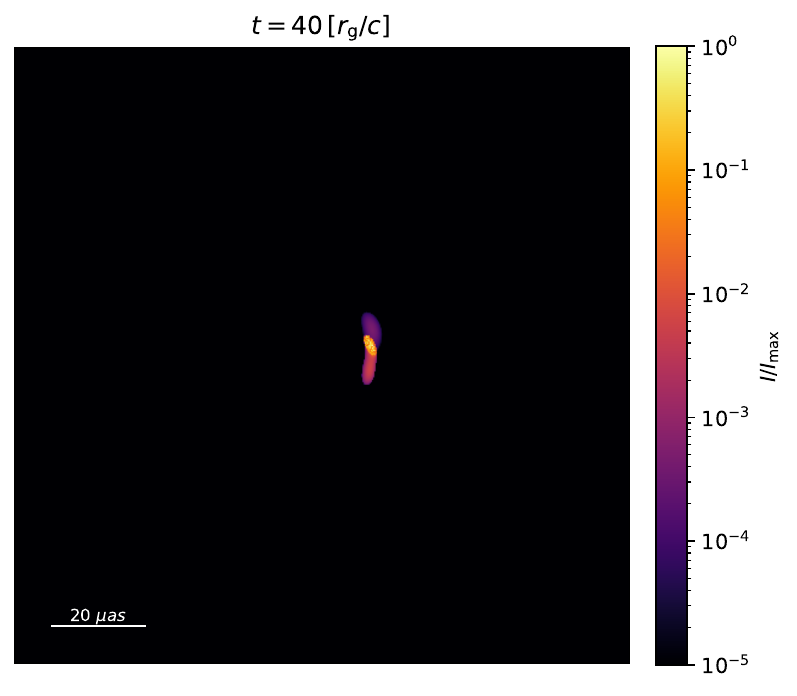}
        \centerline{$t=40,[r_g/c]$}
\end{minipage}\hspace{0.005\textwidth}%
    \begin{minipage}{0.32\textwidth}
        \centering
    \includegraphics[width=\linewidth]{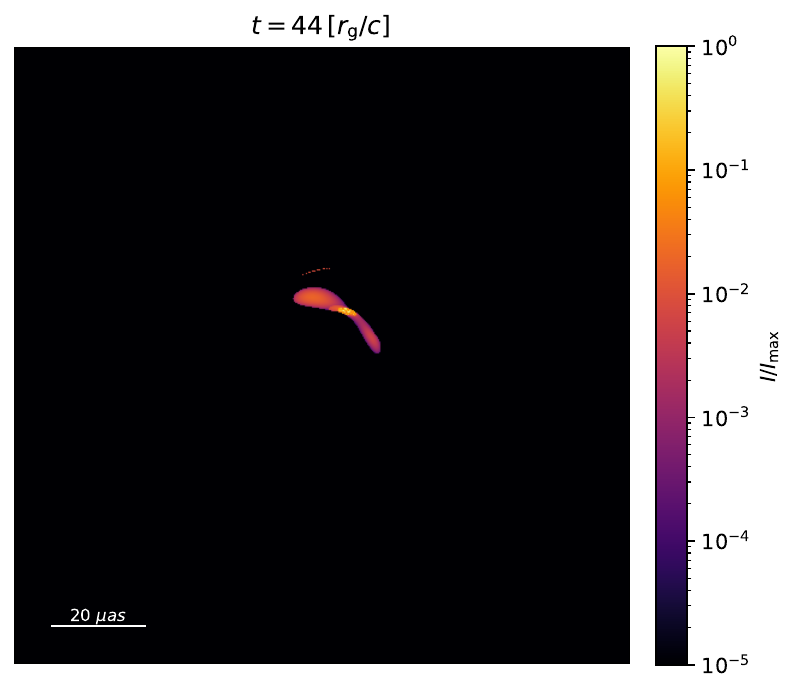}
        \centerline{$t=44\,[r_g/c]$}
\end{minipage}\hspace{0.005\textwidth}%
    \begin{minipage}{0.32\textwidth}
        \centering
    \includegraphics[width=\linewidth]{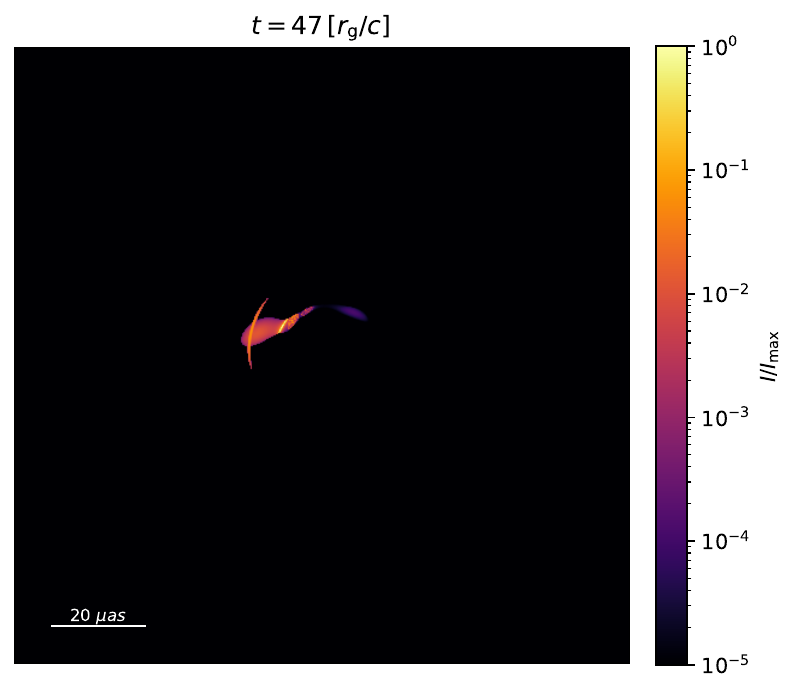}
        \centerline{$t=47,[r_g/c]$}
    \end{minipage}\par\vspace{1em}
    \begin{minipage}{0.32\textwidth}
        \centering
    \includegraphics[width=\linewidth]{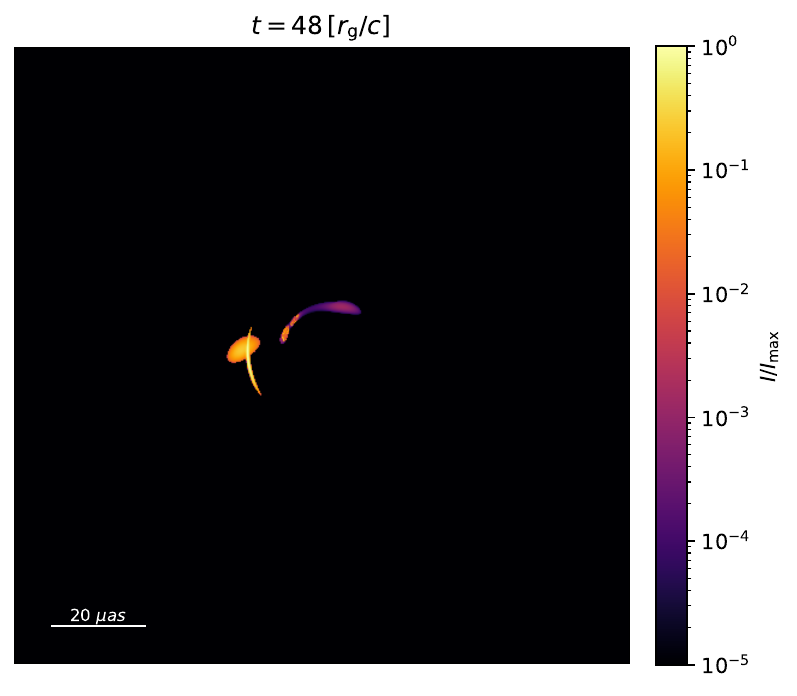}
        \centerline{$t=48,[r_g/c]$}
\end{minipage}\hspace{0.005\textwidth}%
    \begin{minipage}{0.32\textwidth}
        \centering
    \includegraphics[width=\linewidth]{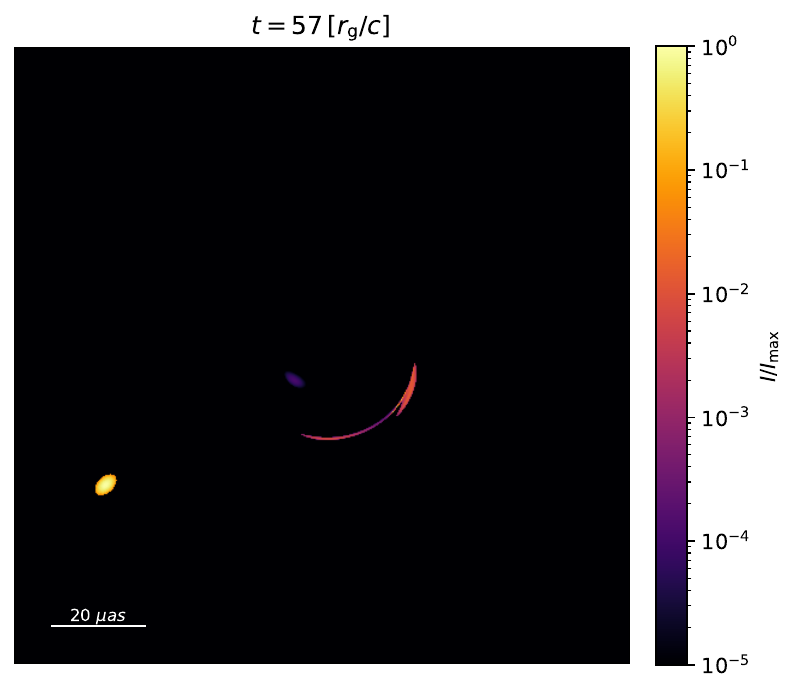}
        \centerline{$t=57,[r_g/c]$}
\end{minipage}\hspace{0.005\textwidth}%
    \begin{minipage}{0.32\textwidth}
        \centering
    \includegraphics[width=\linewidth]{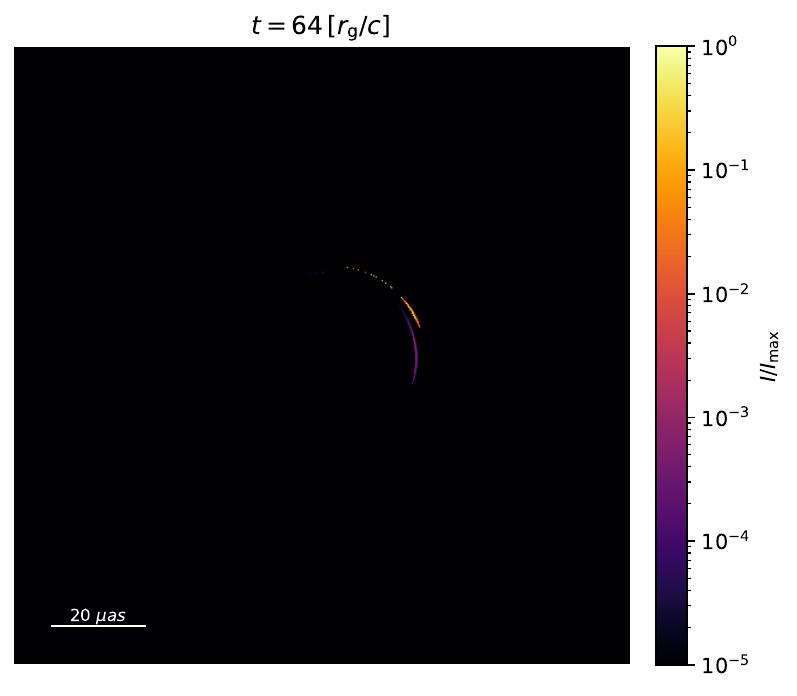}
        \centerline{$t=64,[r_g/c]$}
    \end{minipage}
    \caption{Time evolution of the hotspot intensity distribution around the rotating hairy Horndeski black hole.}
    \label{fig10}
\end{figure*}

As shown in Fig. \ref{fig10}, the radiation image of the plasmoid first appears on the observer's screen at $t=29$. At $t=32$, the image of the initial unsplit hotspot is still visible on the screen. As magnetic reconnection proceeds, the accelerated and decelerated components produced by reconnection begin to exhibit a discernible spatial separation at $t=35$. Subsequently, the two components gradually move apart, and their corresponding images become increasingly separated on the observer's screen. At $t=44$, a prominent secondary image can be observed. By $t=48$, the accelerated and decelerated components have completely separated. Furthermore, at $t=57$, the accelerated component can be seen moving outward, while the decelerated component gradually approaches the black hole. Finally, at $t=64$, the accelerated component has moved out of the field of view, while the decelerated component has fallen into the black hole. At this stage, only secondary and higher-order images produced by gravitational lensing remain on the observer's screen. It can be seen that the two components produced by magnetic reconnection exhibit distinct dynamical behaviors, with the accelerated component moving outward and the decelerated component moving toward the black hole. This evolution is consistent with the theoretical analysis of energy extraction via magnetic reconnection presented above.

\begin{figure}[htbp]
    \centering
    \begin{minipage}{0.42\textwidth}
        \centering        \includegraphics[width=\linewidth]{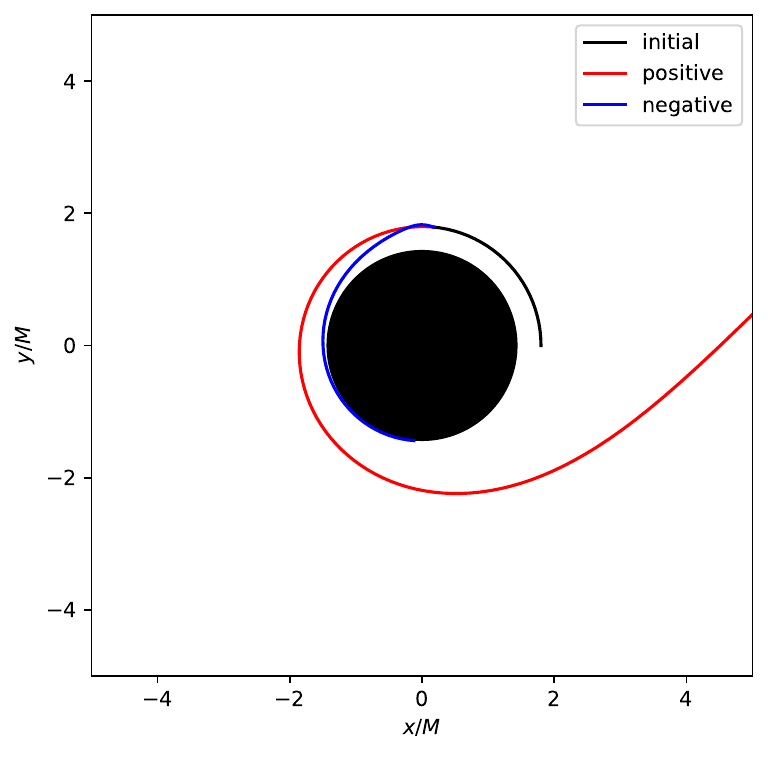}
\end{minipage}\hspace{0.01\textwidth}%
    \begin{minipage}{0.48\textwidth}
        \centering
    \includegraphics[width=\linewidth]{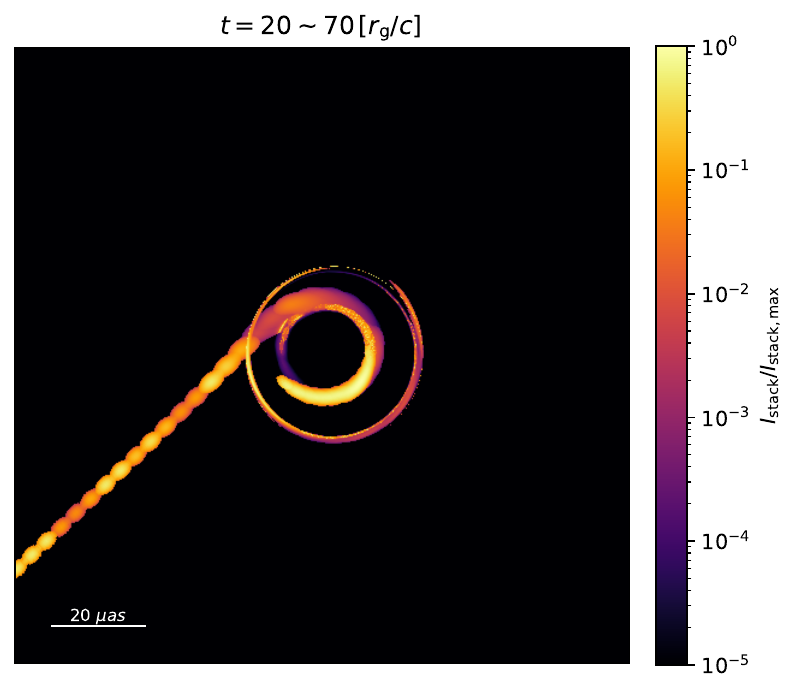}
    \end{minipage}
    \vspace{2em} 
    \begin{minipage}{0.8\textwidth} 
        \centering
    \includegraphics[width=\linewidth]{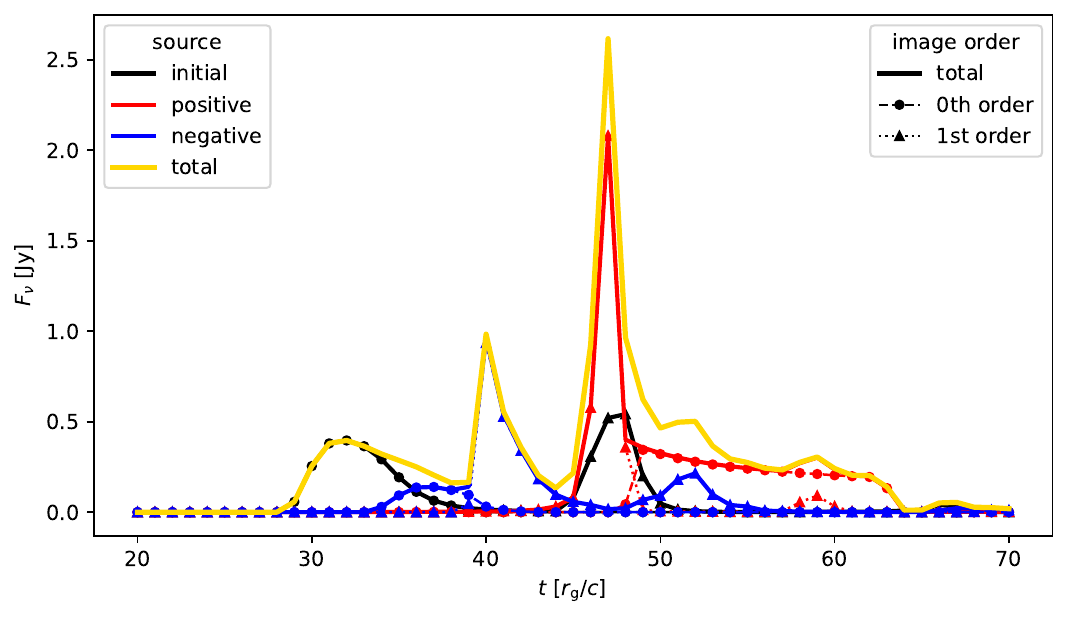}
    \end{minipage}
    \caption{The upper-left panel shows the trajectories of the plasmoid before and after magnetic reconnection in a two dimensional Cartesian coordinate system. The black curve represents the trajectory of the initial hotspot in the absence of magnetic reconnection, while the red and blue curves represent the trajectories of the accelerated and decelerated components after reconnection, respectively. The black disk represents the black hole. The upper-right panel shows the radiation intensity distribution on the observer's screen. The lower panel presents the light curves corresponding to different radiative components and image orders.}
    \label{fig11}
\end{figure}

Furthermore, Fig. \ref{fig11} presents the trajectories of the plasmoid before and after magnetic reconnection, the radiation intensity distribution on the observer's screen and the corresponding light curves. The upper-left panel shows the trajectories of the plasmoid in a two dimensional Cartesian coordinate system. The black curve represents the trajectory of the initial hotspot in the absence of magnetic reconnection, while the red and blue curves correspond to the trajectories of the accelerated and decelerated components produced by magnetic reconnection, respectively. It can be seen that the two components exhibit distinct dynamical behaviors after reconnection. 
The accelerated component carries positive energy and moves outward, whereas the decelerated component carries negative energy and moves toward the black hole. The upper-right panel shows the intensity distribution of the hotspot radiation received by a distant observer on the image plane. As can be seen, distinct ring-like and tail-like emission structures appear in the image. The outer ring is primarily composed of secondary and higher-order images, whereas the inner ring and the tail-like structure correspond to direct primary images. These distinct emission structures reflect the different photon propagation paths in the strong gravitational field of the black hole and the associated gravitational lensing effects.

The lower panel of Fig. \ref{fig11} shows the light curves corresponding to different radiative components and image orders. Three prominent flare peaks can be identified over the course of the evolution. The first flare originates primarily from the primary image of the initial unsplit hotspot, while the second is mainly contributed by the secondary image of the decelerated component. The third flare is primarily caused by superposition of the secondary images of the initial unsplit hotspot and the accelerated component. Although several weaker flare peaks also appear during the subsequent evolution, we focus on the three prominent flares discussed above, as the associated flux variations are relatively small for the weaker peaks. A detailed discussion of the physical mechanisms underlying these flares can be found in Appendix A of \cite{Zhao:2025ouq}.

It is worth noting that the second flare occurs after magnetic reconnection and originates primarily from the secondary image of the negative energy decelerated component. This suggests that the negative energy component produced by magnetic reconnection and its subsequent motion may leave characteristic signatures in the observed light curve. Therefore, the flare associated with the secondary image of the negative energy component may provide a potential observational signature of rotational energy extraction from the black hole via magnetic reconnection.
\clearpage

\subsection{Observational Results without Energy Extraction}
\label{secressub}

To further investigate the observational features of plasmoids produced by magnetic reconnection under different energy extraction conditions, we perform a control calculation in this subsection. Specifically, we vary only the magnetization parameter $\sigma$, while keeping all other parameters unchanged. In particular, the magnetization parameter is set to $\sigma=30$ in the energy extraction case discussed above, whereas it is reduced to $\sigma=3$ in the present case. The magnetic field orientation angle $\xi=\pi/20$, the observer inclination angle $\theta_0=\pi/10$, the observer azimuthal angle $\phi_0=\pi/2$, the Gaussian hotspot size $S=0.2$, and the radial coordinate of the dominant magnetic reconnection X-point $r_x=1.8$ remain unchanged. Furthermore, the spin and hair parameters of the rotating hairy Horndeski black hole are still set to $a=0.85$ and $h=-0.2$, respectively. For the above parameter configuration, numerical calculations yield the energies per unit enthalpy at infinity of the accelerated and decelerated components after magnetic reconnection as $e_+^\infty\approx 3.3320>0$ and $e_-^\infty\approx 0.0937>0$, respectively. It is evident that both components possess positive energies, indicating that the decelerated component no longer carries negative energy. It is worth noting that magnetic reconnection still occurs and produces both accelerated and decelerated components, although the conditions for extracting rotational energy from the black hole are not satisfied for the present parameter configuration.

\begin{figure*}[htbp]
    \centering
    \begin{minipage}{0.42\textwidth}
        \centering
    \includegraphics[width=\linewidth]{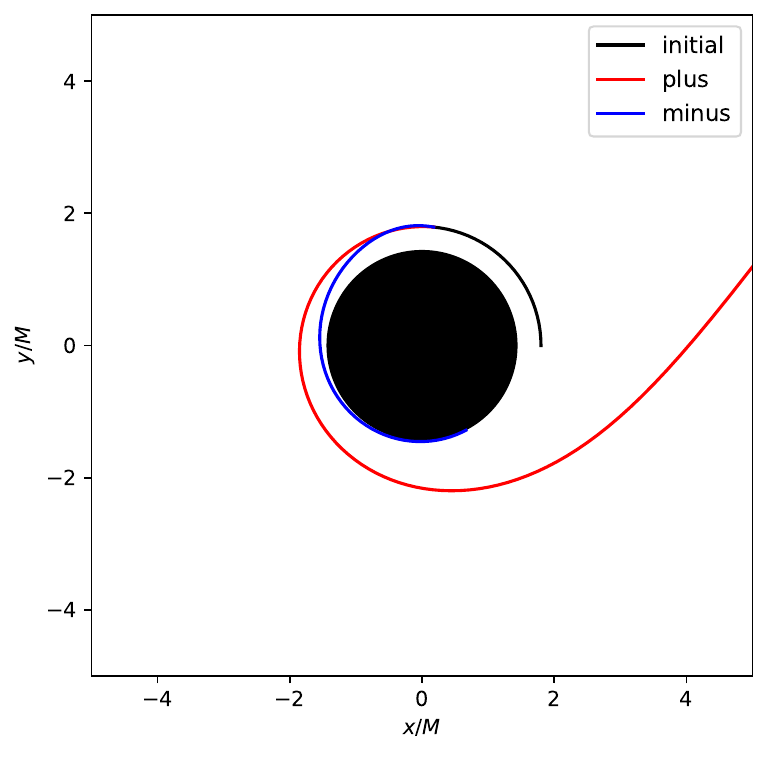}
\end{minipage}\hspace{0.005\textwidth}%
    \begin{minipage}{0.48\textwidth}
        \centering
    \includegraphics[width=\linewidth]{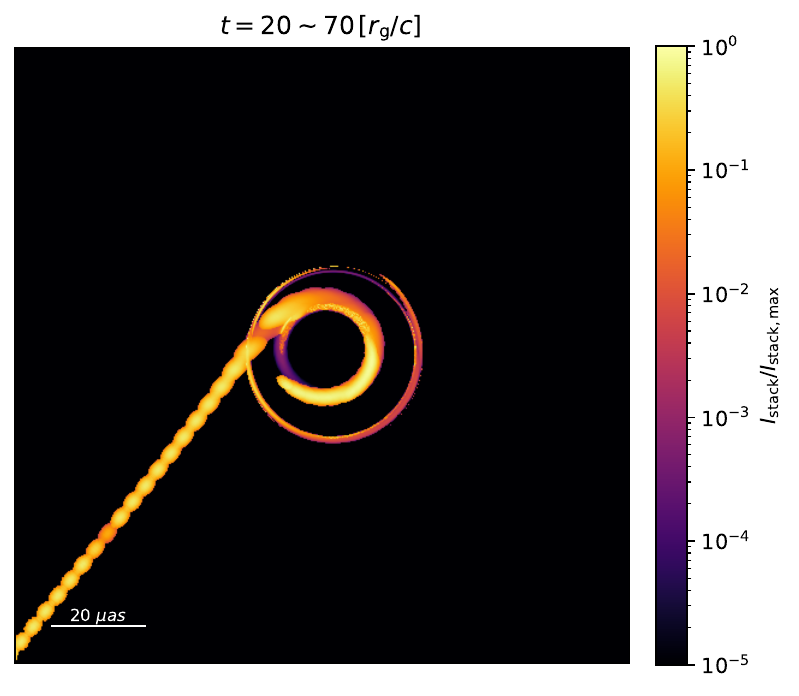}
    \end{minipage}
    \vspace{1.5em} 
    \begin{minipage}{0.8\textwidth}
        \centering
    \includegraphics[width=\linewidth]{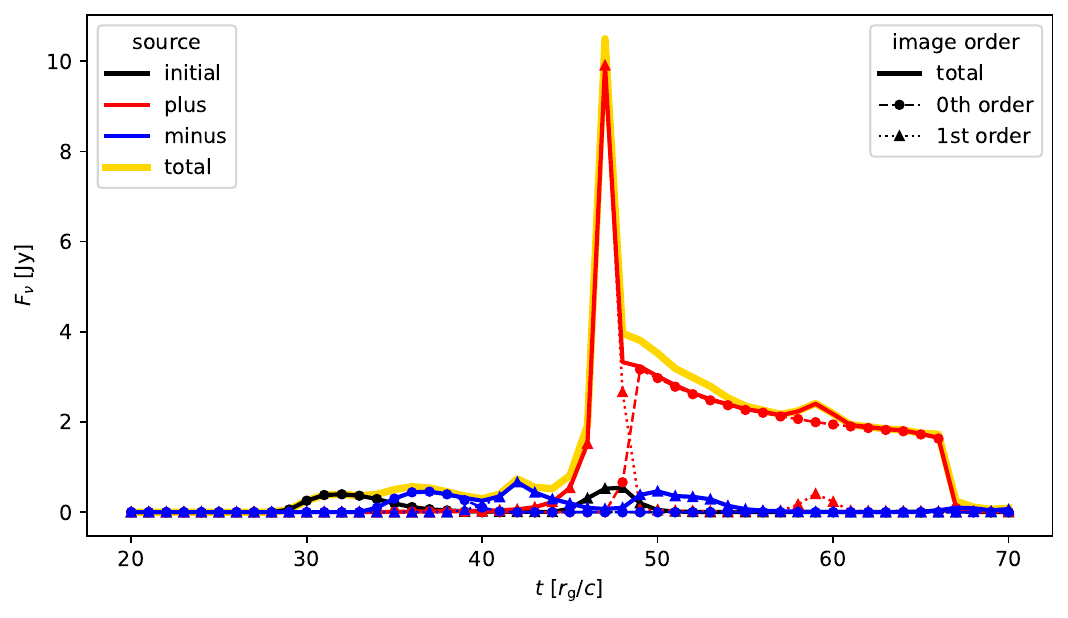}
    \end{minipage}
    \caption{Plasma blob trajectories, hotspot intensity distribution, and light curves in the absence of energy extraction. The upper-left panel shows the trajectories of the plasma blobs in two-dimensional Cartesian coordinates. The black curve represents the trajectory of the initial hotspot in the absence of magnetic reconnection, while the red and blue curves correspond to the trajectories of the accelerated and decelerated components after magnetic reconnection, respectively. The black disk represents the black hole. The upper-right panel shows the radiation intensity distribution on the observer’s screen. The lower panel presents the hotspot light curves corresponding to different emitting components and image orders.}
    \label{fig12}
\end{figure*}

As shown in Fig. \ref{fig12}, the upper-left panel illustrates the trajectories of the plasma blob before and after magnetic reconnection in two dimensional Cartesian coordinates. The black curve represents the trajectory of the initial hotspot in the absence of magnetic reconnection, while the red and blue curves correspond to the trajectories of the accelerated and decelerated components after reconnection, respectively. The black disk represents the black hole. It can be seen that the two components follow different trajectories after magnetic reconnection. Specifically, the accelerated component extends radially outward, whereas the decelerated component remains mainly concentrated in the vicinity of the black hole. Compared with the energy extraction case discussed above, the decelerated component in the present case no longer carries negative energy and therefore cannot extract rotational energy from the black hole by falling into it with negative energy. The upper-right panel shows the intensity distribution of the hotspot radiation received by a distant observer on the image plane. As can be seen, distinct ring-like and tail-like emission structures are still present in the observed image. This indicates that, even when the conditions for energy extraction are not satisfied, the propagation of hotspot radiation in the strong gravitational field of the black hole is still affected by gravitational lensing, giving rise to image structures of different orders. The lower panel of Fig. \ref{fig12} presents the light curves associated with different emitting components and image orders. It can be seen that, before magnetic reconnection occurs, the observed radiation mainly originates from the initial unsplit hotspot. As magnetic reconnection proceeds, the radiative flux from the accelerated component increases rapidly and becomes the dominant contribution to the total light curve. In contrast, the radiative flux from the decelerated component is relatively weak, making its contribution to the total flux comparatively limited. The observed light curve is jointly determined by the contributions from different emitting components and their corresponding image orders.

A comparison between Fig. \ref{fig12} and Fig. \ref{fig11}, which corresponds to the case with energy extraction, reveals differences in the energy properties of the plasma components produced by magnetic reconnection and their associated observational contributions under the two parameter configurations. In the energy extraction case, the decelerated component carries negative energy, and its secondary image makes a significant contribution to the prominent flare in the light curve.However, in the present control case, both components possess positive energies, and the radiative contribution from the decelerated component is relatively weak. These results indicate that the energy properties and dynamical behavior of the plasma components produced by magnetic reconnection influence their respective contributions to the observed light curve. The above findings suggest that the hotspot intensity distributions and light curves may exhibit different observational features under different energy extraction conditions. Therefore, analyzing the observed intensity images and light curves may provide potential observational clues for identifying magnetic reconnection driven energy extraction processes in the vicinity of black holes.

\clearpage

\section{Effects of the Hair Parameter on Hotspot Images}
\label{seceffect}

In the previous sections, we have investigated the energy extraction mechanism from black holes through magnetic reconnection, together with the corresponding hotspot imaging and light curve features. In this section, we investigate the effects of the scalar hair parameter on hotspot imaging and observational features in rotating hairy Horndeski black holes. To this end, we fix the black hole spin parameter at $a=0.85$ and consider three different values of the hair parameter, namely $h=0$, $h=-0.2$, and $h=-0.4$. In particular, the case $h=0$ corresponds to the Kerr black hole. To ensure a consistent comparison among different parameter configurations, all the remaining parameters are kept fixed. Specifically, the magnetization parameter is set to $\sigma=30$, the magnetic field orientation angle to $\xi=\pi/20$, the observer inclination angle to $\theta_0=\pi/10$, the observer azimuthal angle to $\phi_0=\pi/2$, the Gaussian hotspot size to $S=0.2$, and the radial coordinate of the dominant magnetic reconnection X-point to $r_x=1.8$.

For the three parameter configurations considered above, numerical calculations yield the energies per unit enthalpy at infinity of the accelerated and decelerated components produced by magnetic reconnection, together with the radii of the outer event horizon and the outer boundary of the ergoregion in the equatorial plane. Specifically, for $h=0$, we obtain $e_+^\infty=13.9274$, $e_-^\infty=-0.0777$, $r_+=1.5268$, and $r_{e+}=2$. For $h=-0.2$, the corresponding values are $e_+^\infty=9.9166$, $e_-^\infty=-0.1893$, $r_+=1.4254$, and $r_{e+}=2$. Finally, for $h=-0.4$, we obtain $e_+^\infty=8.0239$, $e_-^\infty=-0.2395$, $r_+=1.1536$, and $r_{e+}=2$. It can be seen that, as the absolute value of the hair parameter $h$ increases, the positive energy of the accelerated component gradually decreases, whereas the magnitude of the negative energy carried by the decelerated component increases. Meanwhile, the outer event horizon moves inward, whereas the outer boundary of the ergoregion in the equatorial plane remains unchanged. All three parameter configurations satisfy the energy extraction conditions $e_+^\infty>0$ and $e_-^\infty<0$, as well as $r_+<r_x<r_{e+}$. Therefore, the dominant magnetic reconnection X-point is located inside the ergoregion in all three cases. These results indicate that, within the parameter range considered, variations in the hair parameter do not invalidate the conditions for energy extraction through magnetic reconnection, but do modify the energy distribution between the two plasma components and the spacetime geometry in the vicinity of the black hole.

\begin{figure*}[htbp]
    \centering
    \begin{minipage}[b]{0.32\textwidth}
        \centering
    \includegraphics[width=\linewidth]{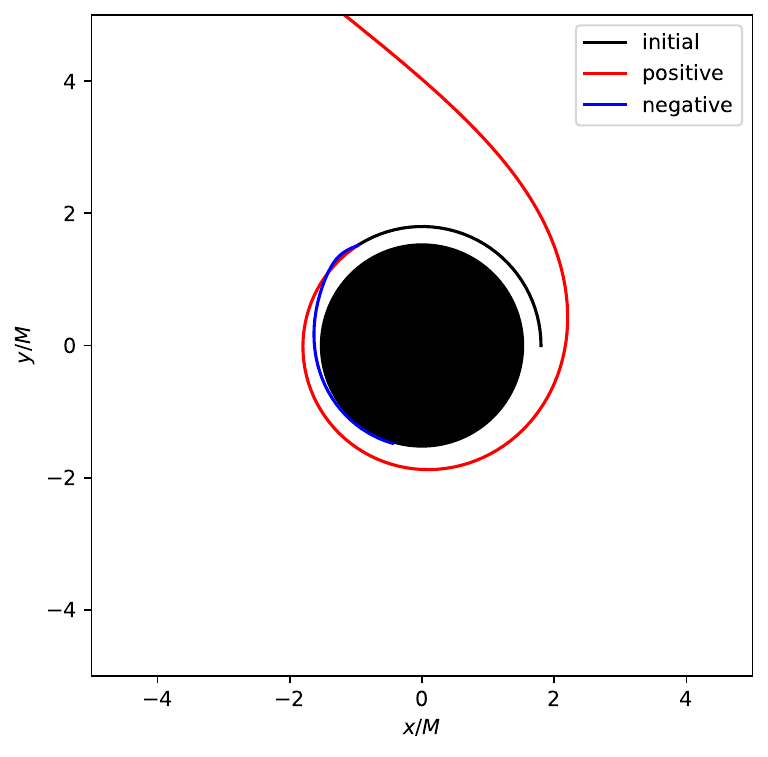}
        \centerline{(1) $h=0$}
\end{minipage}\hspace{0.01\textwidth}%
    \begin{minipage}[b]{0.32\textwidth}
        \centering        \includegraphics[width=\linewidth]{1a.pdf}
        \centerline{(2) $h=-0.2$}
\end{minipage}\hspace{0.01\textwidth}%
    \begin{minipage}[b]{0.32\textwidth}
        \centering        \includegraphics[width=\linewidth]{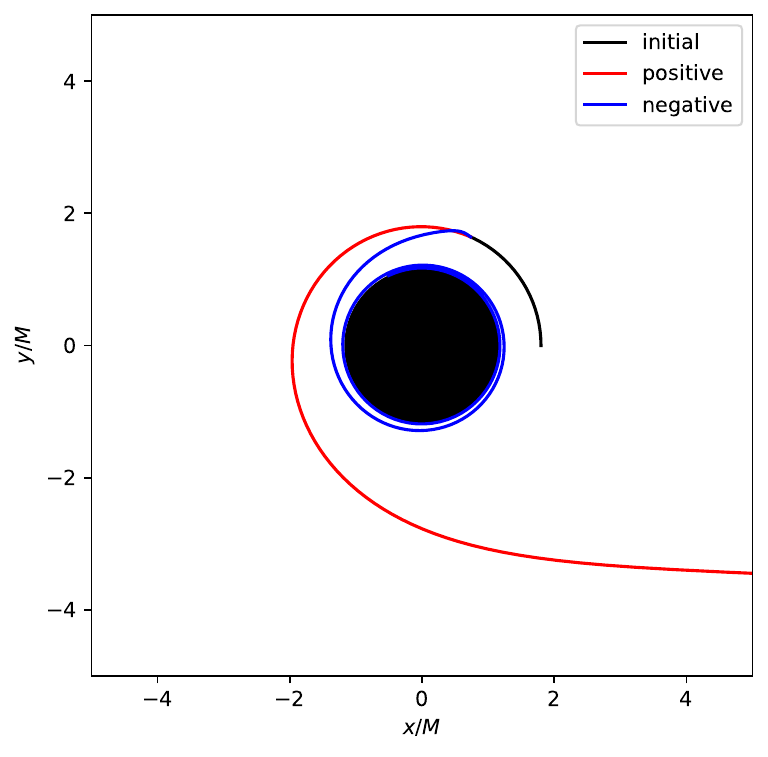}
        \centerline{(3) $h=-0.4$}
    \end{minipage}
    \par\vspace{0.8em}
    \begin{minipage}[b]{0.32\textwidth}
        \centering
    \includegraphics[width=\linewidth]{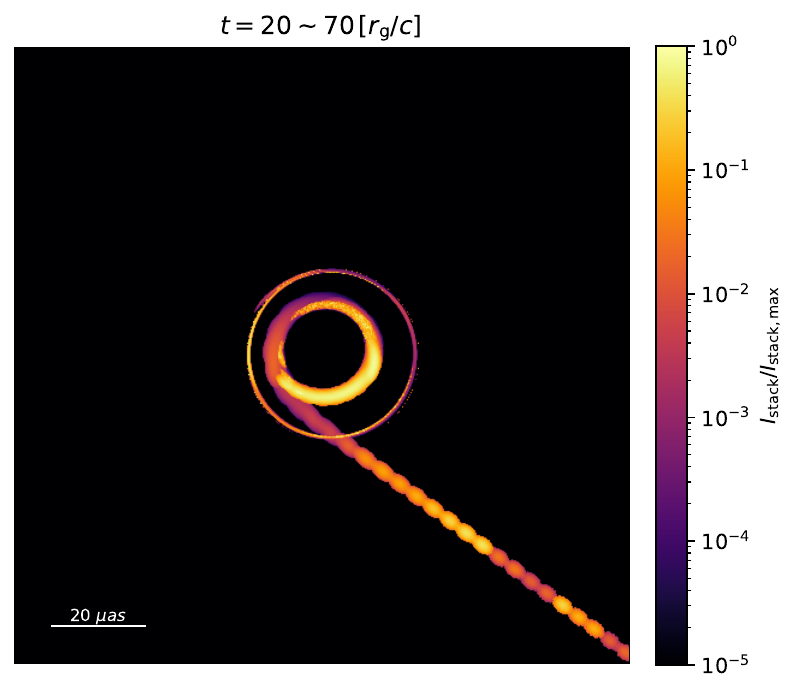}
        \centerline{(1) $h=0$}
\end{minipage}\hspace{0.01\textwidth}%
    \begin{minipage}[b]{0.32\textwidth}
        \centering        \includegraphics[width=\linewidth]{1b.pdf}
        \centerline{(2) $h=-0.2$}
\end{minipage}\hspace{0.01\textwidth}%
    \begin{minipage}[b]{0.32\textwidth}
        \centering        \includegraphics[width=\linewidth]{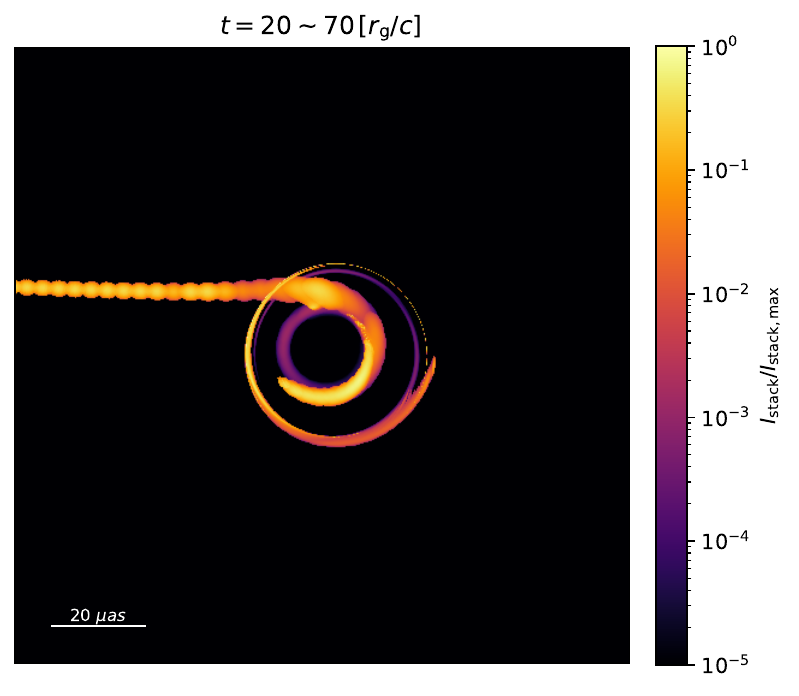}
        \centerline{(3) $h=-0.4$}
    \end{minipage}
    \par\vspace{0.8em}
    \begin{minipage}[b]{0.32\textwidth}
        \centering
    \includegraphics[width=\linewidth]{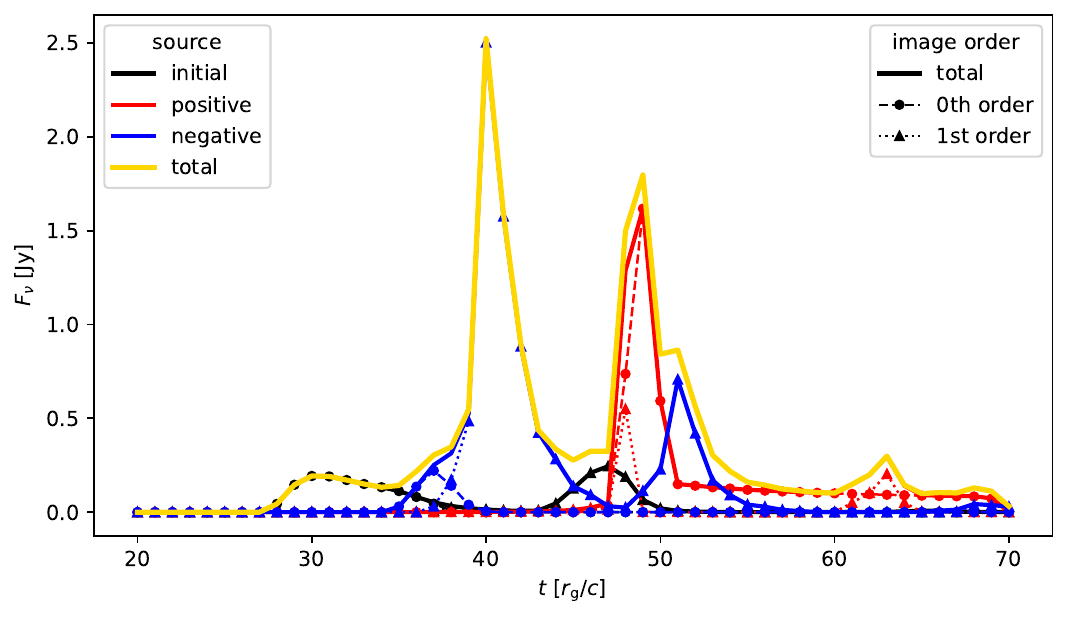}
        \centerline{(1) $h=0$}
\end{minipage}\hspace{0.01\textwidth}%
    \begin{minipage}[b]{0.32\textwidth}
        \centering
    \includegraphics[width=\linewidth]{1c.pdf}
        \centerline{(2) $h=-0.2$}
\end{minipage}\hspace{0.01\textwidth}%
    \begin{minipage}[b]{0.32\textwidth}
        \centering        \includegraphics[width=\linewidth]{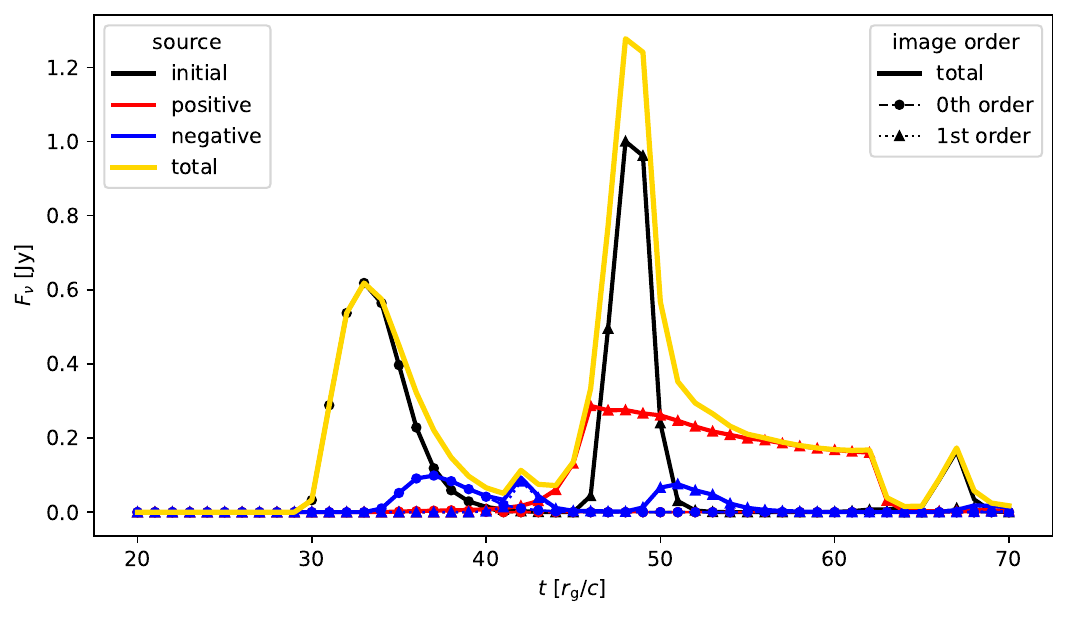}
        \centerline{(3) $h=-0.4$}
    \end{minipage}    
    \caption{Hotspot images and light curves for different values of the scalar hair parameter $h$. From top to bottom, the panels show the plasma blob trajectories, the hotspot intensity distributions on the observer's image plane, and the corresponding light curves.}
    \label{fig13}
\end{figure*}

Fig. \ref{fig13} presents the trajectories of the plasma components, the hotspot intensity distributions on the observer's image plane, and the corresponding light curves for different values of the hair parameter. First, the trajectories in the upper row reveal noticeable differences in the orbital evolution of the accelerated and decelerated components as the hair parameter varies. In particular, the trajectories of the accelerated component in the two dimensional Cartesian coordinate system, as well as their spatial extension directions, change with the hair parameter. Next, the hotspot intensity distributions in the second row show that distinct ring-like and tail-like emission structures are formed on the observer's image plane for all three parameter configurations. The ring-like structures are mainly associated with photon propagation in the strong gravitational field of the black hole and the formation of images of different orders, whereas the tail-like emission structures reflect the motion of the hotspot and the projection of its radiation onto the observer's image plane.

Finally, the third row displays the light curves corresponding to different values of the hair parameter. Similar to the energy extraction cases discussed above, all the light curves exhibit multiple flare features arising from the combined contributions of different emitting components and their corresponding image orders. A further comparison reveals that as the absolute value of $h$ increases, the first flare peak, which originates from the initial plasma blob, becomes significantly stronger. In contrast, the second flare peak, primarily produced by the decelerated component, becomes considerably weaker. The third flare peak does not exhibit a clear overall trend, although the relative contributions from its different emitting components change. It is worth noting that the second flare mainly originates from the secondary image of the decelerated component, which carries negative energy. As the absolute value of the hair parameter increases, the magnitude of the negative energy carried by the decelerated component also increases. Nevertheless, the observed flare produced by its secondary image becomes significantly weaker. This indicates that the energy properties of the plasma components following magnetic reconnection do not directly determine their observed radiative intensities. The observed radiation intensity also depends on the trajectories of the plasma components and the propagation paths of photons.

In summary, variations in the hair parameter not only affect the energy distribution and trajectories of the plasma components produced by magnetic reconnection, but also modify the spatial distribution of hotspot radiation on the observer's image plane and the flare features in the corresponding light curves. For energy extraction through magnetic reconnection, the infall of a negative energy component into the black hole is one of the essential conditions for extracting its rotational energy. The radiation emitted by this component before it falls into the black hole, together with its associated image structures, may provide relevant observational signatures for a distant observer. However, as the absolute value of the hair parameter increases, the flare intensity associated with the secondary image decreases significantly, despite the increasing magnitude of the negative energy carried by the decelerated component. This suggests that an increase in the absolute value of the hair parameter may make the identification of observational signatures associated with energy extraction through magnetic reconnection more challenging when using light curves. Therefore, identifying magnetic reconnection driven energy extraction around a Kerr black hole through its light curve may be relatively easier than doing so around a hairy Horndeski black hole.

\clearpage

\section{Conclusion}
\label{secconclusion}

In this paper, we investigate magnetic reconnection driven energy extraction from rotating hairy Horndeski black holes and further explore the associated observational signatures using a hotspot model. Based on the rotating hairy Horndeski black hole spacetime constructed through the Newman-Janis algorithm, we employ the Comisso-Asenjo mechanism to study magnetic reconnection for plasma moving along prograde circular orbits and plunging region in the equatorial plane. We examine how the black hole spin, hair parameter, plasma magnetization, and magnetic field orientation angle affect the energy extraction conditions, the allowed extraction regions, the extraction power, and the efficiency. Then, we model the plasma components produced by magnetic reconnection as Gaussian hotspots and calculate their trajectories, observed intensity distributions, and corresponding light curves by combining ray-tracing method with radiative transfer. Our main conclusions are summarized as follows.

\begin{enumerate}
\item

The hair parameter of rotating hairy Horndeski black holes affects the event horizon, the ergosphere structure, and the parameter space in which magnetic reconnection can extract energy. In particular, the outer boundary of the ergosphere in the equatorial plane remains at $r=2M$, independently of the black hole spin and hair parameters. As the negative hair parameter $h$ decreases, the event horizon radius decreases, while the allowed energy extraction region shifts toward lower black hole spins and becomes progressively narrower in parameter space. It is worth noting that changes in the allowed extraction region do not necessarily follow the same trend as those in the actual extraction power and efficiency. Within the parameter range considered in this paper, although decreasing $h$ reduces the extent of the allowed extraction region, the extraction efficiency increases for both circular and plunging trajectories satisfying the energy extraction conditions, while the extraction power generally exhibits an increasing trend. These results show that the hair parameter affects not only the parameter conditions under which magnetic reconnection can extract energy but also the power and efficiency of the extraction process.

\item
The plasma motion and magnetic field parameters play important roles in determining the efficiency of energy extraction through magnetic reconnection. For circular orbits, the occurrence of energy extraction is primarily determined by whether the decelerated component can acquire negative energy at infinity. Increasing the magnetization parameter $\sigma$ or decreasing the magnetic field orientation angle $\xi$ facilitates the fulfillment of the negative energy condition, enlarges the allowed energy extraction region, and increases both the extraction power and efficiency. For plunging trajectories, the plasma possesses not only an azimuthal velocity component but also a radial velocity component, leading to a different energy distribution between the two components after magnetic reconnection compared with the circular orbit case. In general, plunging trajectories allow energy extraction over a wider parameter region and at lower black hole spins than circular orbits. They also yield higher extraction power and efficiency, with the differences becoming particularly pronounced near the photon orbit. However, owing to the additional radial motion, the dependence of the extraction power and efficiency on the magnetic field orientation angle no longer follows the same monotonic behavior as in the circular orbit case. These results demonstrate that the plasma motion has a significant influence on magnetic reconnection driven energy extraction and that radial motion should be taken into account when investigating this process near black holes.

\item
The hotspot imaging results show that the motion and radiation of the plasma before and after magnetic reconnection lead to distinct features in the observed images. When the energy extraction conditions are satisfied, the accelerated component carries positive energy and moves outward, whereas the decelerated component carries negative energy and moves toward the black hole. Owing to gravitational lensing in the strong gravitational field, ring-like and tail-like emission structures appear in the observed images, with different image orders corresponding to different photon trajectories. A further analysis of the light curves reveals that multiple prominent flare peaks arise from the direct image of the initial plasma, the secondary image of the negative energy decelerated component, and the secondary images of the initial plasma and the positive energy accelerated component. In particular, the second flare is mainly produced by the secondary image of the negative energy decelerated component. Since this component carries negative energy before falling into the black hole, the associated flare may provide an observational signature of black hole rotational energy extraction driven by magnetic reconnection. As a comparison, when the energy extraction conditions are not satisfied, magnetic reconnection still produces accelerated and decelerated components, but both have positive energies at infinity. In this case, the radiation contribution from the decelerated component is relatively weak, and the light curve is dominated by the initial plasma and the accelerated component. Thus, the two cases exhibit different radiation contributions and corresponding light curve features. Analyzing hotspot light curves together with the contributions from different emitting components may therefore provide potential observational clues for distinguishing magnetic reconnection driven energy extraction from ordinary magnetic reconnection.

\item

The hair parameter affects not only the energy distribution and trajectories of the plasma components after magnetic reconnection but also the hotspot intensity distributions on the observer's image plane and the corresponding light curves. By fixing the other parameters and comparing three cases with $h=0$, $h=-0.2$, and $h=-0.4$, we find that, as $|h|$ increases, the positive energy carried by the accelerated component decreases, whereas the absolute value of the negative energy carried by the decelerated component increases. All three cases satisfy the energy extraction conditions, indicating that variations in the hair parameter do not prevent energy extraction through magnetic reconnection within the parameter range considered here. However, the changes in the light curves do not simply follow the variations in the energies of the plasma components. As $|h|$ increases, the first flare peak, produced mainly by the initial plasma, becomes significantly stronger, whereas the second flare peak, mainly associated with the secondary image of the negative energy decelerated component, becomes substantially weaker. The third flare peak does not exhibit a clear overall trend. It is particularly noteworthy that, although the absolute value of the negative energy carried by the decelerated component increases with $|h|$, the corresponding observed flare from its secondary image becomes weaker. This indicates that the energy of a plasma component alone does not directly determine the observed intensity. The trajectory of the plasma and the propagation path of photons also play important roles in shaping the observed signals. Consequently, identifying observational signatures of magnetic reconnection driven energy extraction may be more challenging in hairy Horndeski black holes. By comparison, energy extraction signatures in the light curves are easier to identify for Kerr black holes.

\end{enumerate}

In summary, this paper investigates the physical processes associated with magnetic reconnection driven energy extraction and hotspot observations near rotating hairy Horndeski black holes. Our results show that scalar hair modifies not only the spacetime geometry and energy extraction properties near the black hole but also the subsequent plasma dynamics and hotspot images. In particular, the flare associated with the secondary image of the negative energy decelerated component has potential observational significance, although its intensity does not increase with the absolute value of the negative energy. This indicates that the physical efficiency of energy extraction and the detectability of its observational signatures are not directly correlated. In future work, we hope to combine more sophisticated radiative models, different viewing geometries, and observational data with higher sensitivity and temporal resolution to further investigate the potential observational signatures of magnetic reconnection driven energy extraction. Such studies may help explore the possibility of identifying this process through hotspot imaging and light curve analysis, and explore the potential for constraining scalar hair in Horndeski black holes through astrophysical observations.

\begin{acknowledgments}
This work is partly supported by the National Natural Science Foundation of China Grants Nos. (12675078, 12605120 and 12505059), China Postdoctoral Science Foundation Grants No. 2025MD784184 and China West Normal University under Grant No. 25KE032.
\end{acknowledgments}

\bibliography{apssamp}

\end{document}